\pdfoutput=1
\documentclass[11pt,a4paper]{article}

\usepackage[margin=1in]{geometry}
\usepackage[T1]{fontenc}
\usepackage[utf8]{inputenc}
\usepackage{lmodern}
\usepackage{microtype}
\usepackage{amsmath,amssymb,bm}
\usepackage{graphicx}
\usepackage{booktabs,tabularx,array}
\usepackage[authoryear,round]{natbib}
\usepackage[font=small,labelfont=bf]{caption}
\usepackage{xcolor}
\usepackage[colorlinks=true,linkcolor=blue!60!black,citecolor=blue!60!black,urlcolor=blue!60!black]{hyperref}

\newcolumntype{P}{>{\raggedright\arraybackslash}p{3.2cm}}
\newcommand{\er}{\varepsilon_{r}}
\newcommand{\sw}{S_{w}}
\newcommand{\tvw}{\phi_{w}}
\newcommand{\ma}{\mathrm{ma}}

\DeclareRobustCommand{\doilink}[1]{\href{https://doi.org/#1}{\nolinkurl{https://doi.org/#1}}}

\title{\textbf{Estimating Vadose-Zone Porosity and Volumetric Water Content Using Implicit Joint Full Waveform Inversion of Seismic and GPR Data}}

\author{%
  Lei Liu$^{1}$, Chao Song$^{1,*}$, Hang Geng$^{1}$, Jing Li$^{1}$, and Cai Liu$^{1}$\\[6pt]
  \small $^{1}$State Key Laboratory of Deep Earth Exploration and Imaging,\\
  \small College of GeoExploration Science and Technology, Jilin University, Changchun, China\\
  \small $^*$Corresponding author: \texttt{chaosong@jlu.edu.cn}
}

\date{}

\begin{document}
\maketitle

\begin{abstract}
Accurate characterization of vadose-zone porosity and volumetric water content is essential for assessing soil water storage, infiltration capacity, and groundwater recharge. Estimating these properties from surface ground penetrating radar (GPR) alone yields nonunique solutions, and conventional petrophysical inversions require empirical relationships calibrated from soil samples. To address these limitations, we develop an implicit joint full-waveform inversion (FWI) method combining surface GPR and seismic surface waves through neural petrophysical representation. Seismic surface waves are sensitive to soil skeleton stiffness, which relates to porosity, whereas GPR waveforms are primarily sensitive to volumetric water content through dielectric permittivity. Two independent neural representation networks continuously represent porosity and water saturation, allowing direct evaluation on seismic and GPR grids of different resolutions. Uncertain petrophysical coefficients are jointly estimated during inversion. To improve accuracy, we replace the conventional normalized squared-error ($L_2$) loss function with a multiscale structural similarity (MS-SSIM) loss function to measure coherence between observed and simulated seismic and GPR waveforms. Under exact petrophysical coefficients on a complex synthetic model where curved stratigraphic units intersect horizontal water saturation interfaces, the proposed method substantially improves volumetric water content accuracy over conventional joint FWI. Even with $\pm20\%$ initial biases in all seven petrophysical coefficients, the proposed method outperforms conventional joint FWI using exact coefficients for volumetric water content and bulk electrical conductivity, revealing equifinality between Archie exponents and water saturation. Synthetic and Rheinstetten, Germany, field tests demonstrate the method for noninvasive vadose-zone porosity and volumetric water content estimation.
\end{abstract}

\section{Introduction}
\label{sec:intro}
Estimation of vadose-zone porosity and volumetric water content helps determine how much water is already stored in the soil and how much pore space remains available for infiltration. Spatial variations in the hydrological parameters, like porosity and water saturation, control how the shallow vadose zone stores and transmits water. Their product defines the volumetric water content, the volume of water per unit bulk volume of soil. Distinguishing between these two hydrological parameters is essential in heterogeneous soils because changes in volumetric water content can arise from variations in porosity, water saturation, or both. Point measurements provide local constraints, whereas dense sampling across a heterogeneous site is costly and often impractical. Noninvasive hydrogeophysical surveys extend spatial coverage continuously across heterogeneous critical-zone architectures \citep{robinson08,vereecken14,binley15,parsekian15}. Time-lapse ground penetrating radar (GPR) and coupled hydrogeophysical inversions have tracked soil-water dynamics and inferred unsaturated hydraulic parameters during infiltration experiments \citep{kowalsky05,busch13,klenk15,yu26}. However, estimating spatial variations in porosity and variations in water saturation in a single survey campaign requires complementary physical sensitivities, particularly where capillary transitions or wetting fronts cross soil-layer boundaries.

Surface and crosshole GPR record direct electromagnetic waves, ground waves, and reflections whose traveltimes and amplitudes respond strongly to subsurface dielectric properties \citep{huisman03,lambot04,klotzsche18,liu23}. Full-waveform inversion (FWI) exploits both phase and amplitude information to invert for sub-wavelength distributions of the electromagnetic wave-propagation parameters relative permittivity and bulk electrical conductivity. Applications of GPR FWI have progressed from crosshole and borehole-to-surface tomography \citep{ernst07,meles10,klotzsche14,gueting17} to on-ground multi-offset surface surveys \citep{busch12,lavoue,qindisp,zhangswc25}. Nevertheless, the accuracy of GPR FWI depends on acquisition aperture, effective source wavelets, and initial subsurface models \citep{klotzsche19,qinsubset24}. A more fundamental limitation is that even an accurate relative permittivity tomogram admits multiple combinations of porosity and water saturation because the relative permittivity of water is much higher than that of air or soil minerals, so the relative permittivity of the soil depends primarily on volumetric water content \citep{topp80}. Furthermore, applying empirical petrophysical relationships after independent inversions introduces resolution-dependent artifacts where measurement sensitivities differ in space, and errors in site-specific petrophysical coefficients propagate directly into hydrological estimates \citep{daylewis05,linde17}.

Multimodal geophysical data joint inversion mitigates single-modality nonuniqueness by linking distinct geophysical datasets through structural similarity or explicit petrophysical relationships \citep{haber97,gallardo04,doetsch10,lindedoetsch16}. Structural constraints such as cross-gradients encourage shared boundary orientations across inverted subsurface models and are effective when subsurface physical properties co-vary across soil-layer boundaries. However, horizontal water saturation interfaces in the vadose zone often intersect dipping or curved soil layers, where shared-gradient penalties can imprint false geometry across subsurface physical parameters. By contrast, joint petrophysical inversion (JPI) couples multimodal geophysical observations through shared hydrological state variables, such as porosity and water saturation. Previous studies have demonstrated this kind of framework for electrical resistance and GPR traveltimes \citep{linde06}, seismic refraction and electrical resistivity in multiphase porous media \citep{wagner19}, and electromagnetic and elastic wavefields \citep{abubakar}. Seismic Love waves are dispersive surface waves with horizontally polarized shear (SH) motion. Seismic waveform inversion of these waves can recover shallow shear-wave velocity \citep{pan16}. Under Gassmann's relation \citep{gassmann}, the frame shear modulus is independent of pore-fluid compressibility. Consequently, seismic shear waves directly constrain porosity, whereas GPR electromagnetic waveforms respond to contrasts in pore-water relative permittivity and pore-water electrical conductivity.

\citet{qin22} demonstrated indirect JPI of seismic Rayleigh-wave and GPR data to image vadose-zone porosity and water saturation in synthetic benchmarks. \citet{qin24} further applied this approach at the Rheinstetten test site using seismic records dominated by Love waves and GPR data. In this indirect petrophysical coupling strategy, porosity is updated sequentially from seismic data alone, and water saturation is subsequently inferred from the estimated porosity and GPR-derived relative permittivity alone. Throughout this study, we define conventional methods as standard FWI and joint inversion workflows that update subsurface physical parameters (hydrological or geophysical properties) directly on discrete numerical grids, estimating a separate physical parameter value in each grid cell. Like other conventional joint inversions, conventional sequential workflows treat empirical petrophysical relationships as fixed constraints established beforehand through laboratory soil sample measurements. Such laboratory measurements are costly to acquire and often fail to represent undisturbed heterogeneous soils at the survey scale. In addition, conventional sequential workflows neglect cross-sensitivities such as GPR traveltime sensitivity to host porosity and conductive attenuation sensitivity to water saturation, and require spatial interpolation between the coarser grid used for seismic modeling and the finer grid used for GPR modeling.

Recent advances in implicit neural-reparameterized FWI offer an effective approach to address discrete cross-grid coupling and the ill-posedness of the inversion. Rather than using conventional methods or relying on supervised mappings trained on external synthetic datasets, neural-reparameterized FWI represents subsurface physical parameters through neural networks, which will be optimized directly through seismic or electromagnetic waveform residuals \citep{wu19,hewang21,zhu22,song26}. This network architecture introduces an implicit smoothness prior that suppresses high-wavenumber small-scale artifacts without spatial gradient filtering. Implicit FWI uses coordinate-based sinusoidal representation networks (SIRENs) \citep{sitzmann} to parameterize subsurface physical properties as continuous functions of spatial coordinates \citep{song22,sun,du24,yangma25}. These continuous coordinate representations tend to recover large-scale model structures before finer-scale details, thereby reducing the risk of convergence to local minima. Moreover, trade-offs between hydrological parameters and petrophysical coefficients can also arise.

In this study, we develop an implicit joint FWI framework of seismic and GPR data that simultaneously inverts for subsurface hydrological parameters and petrophysical coefficients. We use two independent dual-frequency SIRENs to represent porosity and water saturation as continuous spatial fields, accommodating distinct and intersecting interfaces while reducing structural crosstalk. Both fields are evaluated directly on the computational grids of DeepGPR, an electromagnetic wave solver \citep{liu26cageo,deepgpr}, and Deepwave, a seismic wave solver \citep{deepwave}. Through direct petrophysical coupling, differentiable petrophysical relationships based on the complex refractive index model (CRIM), Archie's law, and Gassmann--Nur frame relations couple both networks end-to-end so that porosity and water saturation are jointly updated via the chain rule using seismic and electromagnetic wave-propagation parameter sensitivities (shear-wave velocity, bulk density, relative permittivity, and bulk electrical conductivity). Petrophysical coefficients are co-inverted as bounded unknowns alongside the neural-network weights. We introduce a depth-dependent weighting scheme that balances the contributions of seismic and GPR data to water saturation updates based on their respective sensitivities. This scheme suppresses poorly constrained updates in regions where both data types exhibit low sensitivity. In addition, we introduce a multiscale structural similarity (MS-SSIM) loss function \citep{ssim,he26tgrs,he26geoph} into the proposed framework to mitigate the cycle-skipping issue. A synthetic vadose-zone model with intersecting porosity and water saturation interfaces is designed to investigate the ability of the proposed method to resolve structurally distinct hydrological parameters. We evaluate the individual contributions of continuous neural parameterization and direct petrophysical coupling using both normalized $L_2$ and MS-SSIM loss functions. We further perturb all seven petrophysical coefficients by $\pm10\%$ and $\pm20\%$ in two separate experiments to assess the robustness of petrophysical self-calibration against uncertainties in the initial coefficients. We compare the resulting estimates with those obtained from conventional joint FWI using exact petrophysical coefficients. We then apply the proposed implicit joint FWI method to the Rheinstetten backfilled trench and compare the FWI results with published conventional indirect JPI sections, gravimetric water content measurements on borehole samples, dynamic probing logs, and withheld cross-trench seismic shots.

\section{Implicit Joint FWI}
\subsection{Petrophysical Relationships and Multimodal Geophysical Data Simulation}
  \begin{figure}[!htb]
    \centering
    \includegraphics[width=0.90\textwidth]{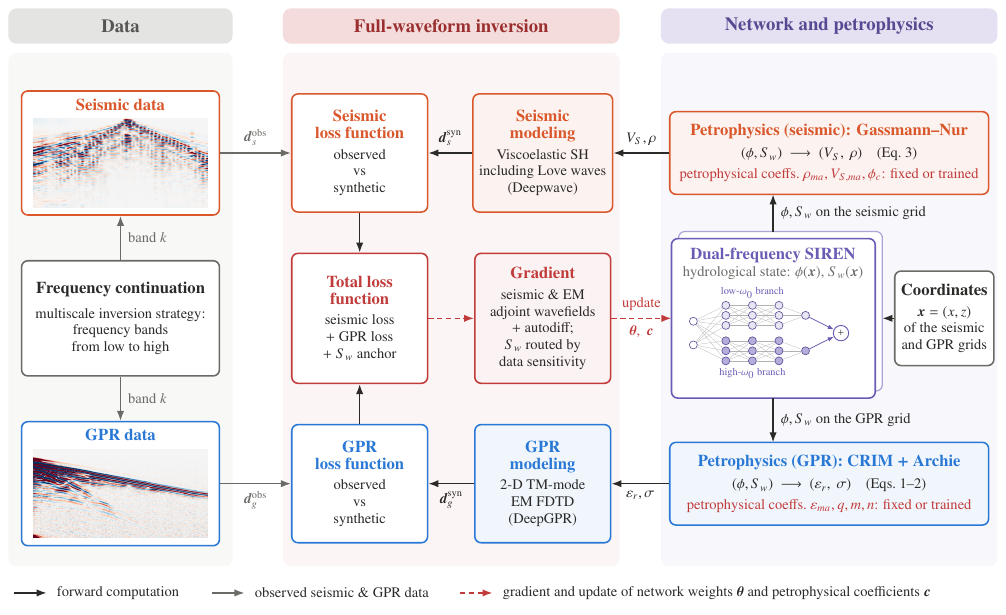}
    \caption{Implicit joint FWI workflow of seismic and GPR data. Dual-frequency SIRENs represent continuous hydrological parameters, namely porosity $\phi(\mathbf{x})$ and water saturation $\sw(\mathbf{x})$, coupled to the seismic and electromagnetic wavefield solvers through differentiable petrophysical relationships with fixed or jointly calibrated petrophysical coefficients. Solid arrows indicate forward wavefield modeling and observed seismic and GPR data; dashed arrows indicate sensitivity-weighted adjoint updates.}
    \label{fig:flow}
  \end{figure}
Let $\mathbf{x}=(x,z)$ denote lateral distance and depth (positive downward). The subsurface hydrological state comprises porosity ($\phi(\mathbf{x})$) and water saturation ($\sw(\mathbf{x})$), whose product defines the volumetric water content ($\tvw(\mathbf{x})=\phi(\mathbf{x})\sw(\mathbf{x})$). For unsaturated soils, CRIM \citep{birchak} and Archie's law \citep{archie} relate $(\phi,\sw)$ to the electromagnetic wave-propagation parameters relative permittivity ($\er$) and bulk electrical conductivity ($\sigma$):
\begin{align}
\sqrt{\er}&=(1-\phi) a+\phi(1-\sw)+\phi\sw b,\label{eq:crim}\\
\sigma&=q\phi^m\sw^n,\qquad q=\sigma_w/a_A.\label{eq:archie}
\end{align}
where $a=\sqrt{\varepsilon_{\ma}}$ and $b=\sqrt{\varepsilon_w}$ are the square roots of matrix relative permittivity and pore-water relative permittivity, respectively. Air relative permittivity is unity, $a_A$ is Archie's tortuosity factor, $m$ and $n$ are cementation and saturation exponents, and $q=\sigma_w/a_A$ groups pore-water electrical conductivity $\sigma_w$ with $a_A$. Rewriting Eq.~\ref{eq:crim} as $\sqrt{\er}=a+(1-a)\phi+(b-1)\tvw$ illustrates why GPR constrains volumetric water content far more strongly than either porosity or water saturation individually: for typical quartzitic sediments ($a=\sqrt{4.6}$, $b=9$), the coefficients multiplying $\phi$ and $\tvw$ are approximately $-1.14$ and $+8.0$, allowing opposing variations in porosity and water saturation to compensate one another.

The seismic petrophysical relationship combines Gassmann's fluid-independent shear modulus with the critical-porosity frame relation of \citet{nur} to map $(\phi,\sw)$ to bulk density ($\rho$), frame shear modulus ($\mu$), and shear-wave velocity ($V_S$):
\begin{align}
\rho&=(1-\phi)\rho_{\ma}+\phi[\sw\rho_w+(1-\sw)\rho_a],\nonumber\\
\mu&=(1-\phi/\phi_c)\rho_{\ma} V_{S,\ma}^2,\qquad V_S=\sqrt{\mu/\rho}.\label{eq:sh}
\end{align}
where $\rho_{\ma}$ is matrix density, $\phi_c$ is critical porosity, $V_{S,\ma}$ is matrix shear-wave velocity, $\rho_w=1000$ kg/m$^3$ is pore-water density, and $\rho_a=1.29$ kg/m$^3$ is air density. Water saturation affects the seismic mechanical response only through bulk density $\rho$, whereas porosity directly governs frame shear modulus $\mu$. In the GPR modality, both electromagnetic wave speed and conductive attenuation depend strongly on volumetric water content. To update the hydrological parameters $\phi$ and $\sw$, we differentiate the seismic waveform loss function with respect to the seismic wave-propagation parameters $V_S$ and $\rho$ and the GPR waveform loss function with respect to the electromagnetic wave-propagation parameters $\er$ and $\sigma$, then apply the chain rule through Eqs.~\ref{eq:crim}--\ref{eq:sh}. Table~\ref{tab:params} summarizes all seismic, GPR, and hydrological parameters involved in the joint inversion framework, including their symbols, trainability, and roles (with the SIREN weights detailed in Section~\ref{sec:implicit}).

\begin{table}[!htb]
\centering
\caption{Summary of seismic, GPR, and hydrological parameters involved in the implicit joint FWI framework.}
\label{tab:params}
\footnotesize\setlength{\tabcolsep}{3pt}\renewcommand{\arraystretch}{1.04}
\begin{tabularx}{\linewidth}{@{}lPcc>{\raggedright\arraybackslash}X@{}}
\toprule
Category & Parameter name & Symbol & Trainable & Role and description\\
\midrule
Seismic
  & Shear-wave velocity & $V_S$ & -- & Seismic wave-propagation parameter mapped via Eq.~\ref{eq:sh}\\
  & Bulk density & $\rho$ & -- & Seismic wave-propagation parameter mapped via Eq.~\ref{eq:sh} ($\mu=\rho V_S^2$)\\
  & Matrix density & $\rho_{\ma}$ & $\checkmark$ & Seismic petrophysical coefficient in Gassmann--Nur relation\\
  & Matrix shear-wave velocity & $V_{S,\ma}$ & $\checkmark$ & Seismic petrophysical coefficient governing solid-frame stiffness\\
  & Critical porosity & $\phi_c$ & $\checkmark$ & Seismic petrophysical coefficient in Nur's frame relation\\
\midrule
GPR
  & Relative permittivity & $\er$ & -- & Electromagnetic wave-propagation parameter via CRIM (Eq.~\ref{eq:crim})\\
  & Bulk electrical conductivity & $\sigma$ & -- & Electromagnetic wave-propagation parameter via Archie's law (Eq.~\ref{eq:archie})\\
  & Matrix relative permittivity & $\varepsilon_{\ma}$ & $\checkmark$ & GPR petrophysical coefficient in CRIM (Eq.~\ref{eq:crim})\\
  & Pore-water conductivity / tortuosity & $q$ & $\checkmark$ & Ratio $q=\sigma_w/a_A$ of pore-water conductivity to Archie's tortuosity factor (log-bounded)\\
  & Cementation exponent & $m$ & $\checkmark$ & GPR petrophysical coefficient in Archie's law (Eq.~\ref{eq:archie})\\
  & Saturation exponent & $n$ & $\checkmark$ & GPR petrophysical coefficient in Archie's law (Eq.~\ref{eq:archie})\\
\midrule
Hydrological
  & Porosity & $\phi$ & -- & Target hydrological field parameterized continuously by $\bm{\theta}_\phi$\\
  & Water saturation & $\sw$ & -- & Target hydrological field parameterized continuously by $\bm{\theta}_{\sw}$\\
  & Volumetric water content & $\tvw$ & -- & Derived hydrological target defined as $\tvw=\phi\sw$\\
  & SIREN weights & $\bm{\theta}_\phi,\bm{\theta}_{\sw}$ & $\checkmark$ & Trainable network weights representing $\phi(\mathbf{x})$ and $\sw(\mathbf{x})$ (Eq.~\ref{eq:net})\\
\bottomrule
\end{tabularx}
\par\vspace{3pt}
\parbox{\linewidth}{\raggedright\footnotesize Note. Checkmarks ($\checkmark$) indicate directly trainable variables updated by the optimizer: the SIREN weights ($\bm{\theta}_\phi,\bm{\theta}_{\sw}$) are trained in all inversions, whereas the seven petrophysical coefficients are trained during self-calibration and held fixed when reference values are prescribed. Dashes (--) denote spatial fields evaluated from the networks and petrophysical relationships rather than directly trained variables. Fluid and air physical constants ($\varepsilon_w=81$, $\varepsilon_a=1$, $\rho_w=1000\text{ kg/m}^3$, and $\rho_a=1.29\text{ kg/m}^3$) are held fixed throughout all inversions.}
\end{table}

Electromagnetic wave propagation is simulated with the DeepGPR package \citep{deepgpr}, which solves the 2-D transverse-magnetic (TM) Maxwell system for the out-of-plane electric field $E_y(x,z,t)$ and in-plane magnetic components $(H_x,H_z)$:
\begin{equation}
\varepsilon_0\er\,\frac{\partial E_y}{\partial t}+\sigma E_y=\frac{\partial H_x}{\partial z}-\frac{\partial H_z}{\partial x}-J_y,\qquad
\mu_0\,\frac{\partial H_x}{\partial t}=\frac{\partial E_y}{\partial z},\qquad
\mu_0\,\frac{\partial H_z}{\partial t}=-\frac{\partial E_y}{\partial x},\label{eq:maxwell}
\end{equation}
where $\varepsilon_0$ and $\mu_0$ denote free-space permittivity and permeability and $J_y$ is the out-of-plane dipole source current density. Eq.~\ref{eq:maxwell} is discretized on a Yee staggered finite-difference time-domain (FDTD) grid \citep{yee} with fourth-order spatial operators and second-order leapfrog time stepping. An air buffer ($\er=1$, $\sigma=0$) is placed above $z=0$ to capture electromagnetic air waves, ground waves, and free-surface radiation without artificial top reflections. Convolutional perfectly matched absorbing layers (CPML) surround all exterior boundaries, and transmitter and receiver antennas are positioned in the air cell immediately above the ground surface.

We simulate the seismic SH wavefield and the seismic Love waves supported by shallow layering using the 2-D velocity--stress equations for particle velocity $v_y(x,z,t)$ perpendicular to the survey plane and shear stresses $(\tau_{xy},\tau_{zy})$ \citep{virieux84}:
\begin{equation}
\rho\,\frac{\partial v_y}{\partial t}=\frac{\partial\tau_{xy}}{\partial x}+\frac{\partial\tau_{zy}}{\partial z}+f_y,\qquad
\frac{\partial\tau_{xy}}{\partial t}=\mu\,\frac{\partial v_y}{\partial x},\qquad
\frac{\partial\tau_{zy}}{\partial t}=\mu\,\frac{\partial v_y}{\partial z},\label{eq:shwave}
\end{equation}
where $f_y$ is the out-of-plane line-force source. We solve Eq.~\ref{eq:shwave} via an exact variable-density viscoacoustic mapping in Deepwave ($\rho_{\mathrm{eff}}\partial_t\mathbf{v}_a=-\nabla P_a$, $K^{-1}\partial_t P_a=-\nabla\!\cdot\!\mathbf{v}_a+s_a$, fourth-order staggered spatial operators and second-order time stepping). Introducing a constant reference modulus $\mu_*$ and setting acoustic pressure $P_a=v_y$, acoustic particle velocity $\mathbf{v}_a=-(\tau_{xy},\tau_{zy})/\mu_*$, effective bulk modulus $K=\mu_*/\rho$, effective acoustic density $\rho_{\mathrm{eff}}=\mu_*/\mu=\mu_*/(\rho V_S^2)$, and acoustic source $s_a=f_y/\mu_*$ reproduces Eq.~\ref{eq:shwave} identically with seismic shear-wave speed $\sqrt{K/\rho_{\mathrm{eff}}}=\sqrt{\mu/\rho}=V_S$. A rigid acoustic top boundary enforces the exact traction-free surface condition $\tau_{zy}|_{z=0}=0$ required for dispersive seismic Love waves, with vertical component $v_{a,z}=0$ imposed half a cell above the top velocity row so that grid row $i_z$ lies at depth $(i_z+1/2)\Delta z$, where $\Delta z$ is the vertical grid spacing. Along the lateral and bottom edges, perfectly matched layer (PML) absorbing boundaries with a fixed reference velocity damp outgoing seismic waves. Viscoelastic attenuation is modeled by a spatially uniform single standard linear solid (SLS) \citep{bohlen02}.

\subsection{Implicit Joint FWI and Petrophysical Self-Calibration}
\label{sec:implicit}
\begin{figure}[!htb]
    \centering
    \includegraphics[width=0.95\textwidth]{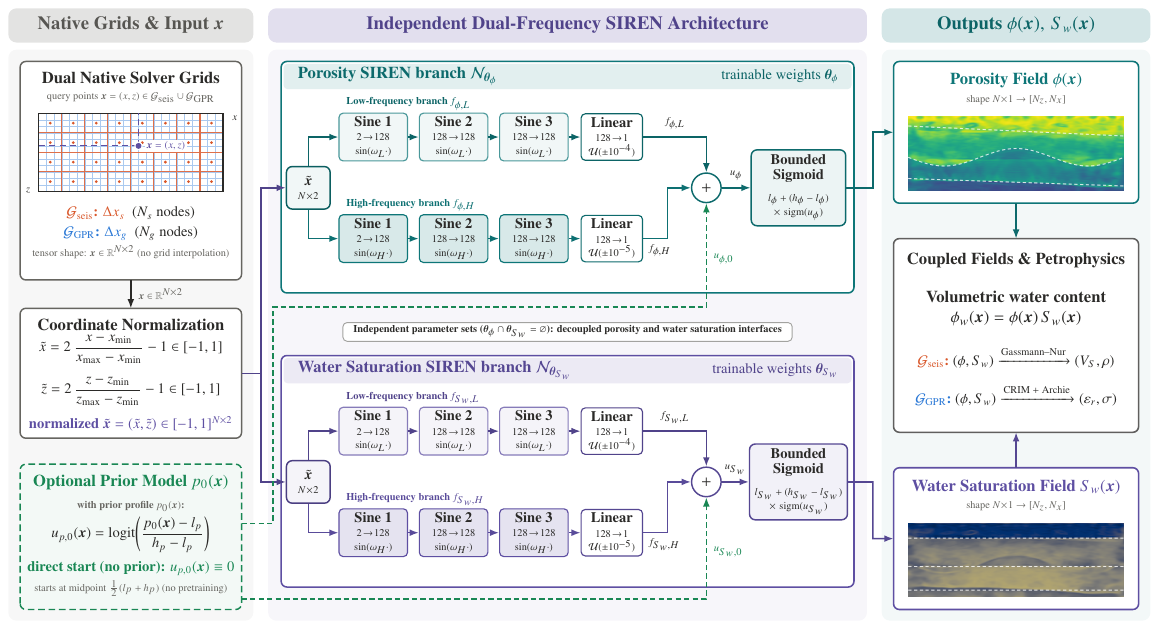}
    \caption{Architecture of the two independent dual-frequency SIRENs representing the hydrological parameters porosity $\phi(\mathbf{x})$ and water saturation $\sw(\mathbf{x})$ across the native seismic and GPR solver grids. Each sinusoidal layer evaluates $\mathbf{h}^{(\ell)}=\sin(\omega_0(\mathbf{W}_\ell\mathbf{h}^{(\ell-1)}+\mathbf{b}_\ell))$ with network weights $\mathbf{W}_1\sim\mathcal{U}(\pm1/2)$ and $\mathbf{W}_{2,3}\sim\mathcal{U}(\pm\sqrt{6/128}/\omega_0)$. To enforce physical bounds $(l_p,h_p)$, the summed low- and high-frequency branch outputs $f_{p,L}(\tilde{\mathbf{x}})+f_{p,H}(\tilde{\mathbf{x}})$ pass through a bounded sigmoid activation $p(\mathbf{x})=l_p+(h_p-l_p)\operatorname{sigmoid}(u_p(\mathbf{x}))$. An optional prior offset $u_{p,0}(\mathbf{x})$ allows the inversion to start from a homogeneous or 1-D linear initial hydrological model without pretraining, whereas omitting it starts directly from an uninitialized random network state.}
    \label{fig:net}
  \end{figure}

Figure~\ref{fig:flow} illustrates the workflow of the proposed implicit joint FWI framework. Each hydrological parameter $p$ ($\phi$ or $\sw$) is parameterized continuously by a dual-frequency SIREN mapped through a bounded sigmoid activation to enforce physical bounds $(l_p,h_p)$ (Figure~\ref{fig:net}). For normalized coordinates $\tilde{\mathbf{x}}\in[-1,1]^2$,
\begin{align}
u_p(\mathbf{x})&=u_{p,0}(\mathbf{x})+f_{p,L}(\tilde{\mathbf{x}})+f_{p,H}(\tilde{\mathbf{x}}),\nonumber\\
p(\mathbf{x})&=l_p+(h_p-l_p)\operatorname{sigmoid}(u_p(\mathbf{x})),\label{eq:net}
\end{align}
where $u_p(\mathbf{x})$ is the unconstrained pre-sigmoid output, $f_{p,L}$ and $f_{p,H}$ are three-layer sinusoidal subnetworks of width 128 initialized with small random weights, and $u_{p,0}(\mathbf{x})$ is an optional prior offset. The frequency factors $\omega_L$ and $\omega_H$ are chosen to favor low- and high-spatial-frequency representations, respectively, enabling the two subnetworks to capture large-scale background variations and fine-scale structural details. $l_p$ and $h_p$ denote the prescribed lower and upper bounds of the physical parameter $p$, respectively. Through $u_{p,0}(\mathbf{x})$, the inversion can start from a prescribed prior hydrological model, such as a homogeneous half-space or a 1-D linear depth gradient, without pretraining; alternatively, omitting $u_{p,0}(\mathbf{x})$ starts directly from randomly initialized networks close to the midpoint of the prescribed bounds, $(l_p+h_p)/2$. Porosity and water saturation use independent neural-network weights $\bm{\theta}_\phi$ and $\bm{\theta}_{\sw}$. Both networks are evaluated directly on the seismic and GPR computational grids, eliminating the need for spatial interpolation between grids.

We treat seven petrophysical coefficients $\mathbf{c}=(\rho_{\ma}, V_{S,\ma}, \allowbreak\phi_c, \allowbreak\varepsilon_{\ma}, q, m, n)$ in Eqs.~\ref{eq:crim}--\ref{eq:sh} as trainable unknowns and optimize them alongside the neural-network weights $\bm{\theta}$ by minimizing the joint seismic and GPR waveform loss functions. A sigmoid map constrains each petrophysical coefficient to its physical range, with the bounds for $q$ imposed in logarithmic space. This yields the differentiable forward chain $\mathbf{x}\xrightarrow{\bm{\theta}}\allowbreak(\phi,\sw)\xrightarrow{\mathbf{c}}\allowbreak(V_S,\rho,\er,\sigma)$.

The form of the petrophysical relationships and the effects of their coefficients across the entire observation domain support joint estimation of $\mathbf{c}$ and the subsurface 2-D distributions of $\phi(x,z)$ and $\sw(x,z)$. Because Eqs.~\ref{eq:crim}--\ref{eq:sh} are closed-form mappings, discrete-adjoint seismic and GPR waveform sensitivities propagate to $\mathbf{c}$ through the chain rule without finite-difference approximations. The seven petrophysical coefficients are treated as spatially invariant parameters, whereas porosity and water saturation are represented as continuous, spatially varying fields by two independent dual-frequency SIRENs. This neural parameterization provides implicit regularization that suppresses artifacts in the hydrological models that may otherwise compensate for inaccuracies in the petrophysical relationships. In contrast to localized variations in hydrological parameters, biases in the spatially invariant petrophysical coefficients can introduce discrepancies in seismic Love-wave dispersion, GPR reflection moveout, and electromagnetic attenuation across the survey area. The complementary sensitivities of seismic and GPR waveforms help distinguish these discrepancies from those arising from spatial variations in porosity and water saturation, thereby facilitating the joint estimation of hydrological parameters and petrophysical coefficients.

\subsection{Depth-Dependent Sensitivity Analysis and Gradient Weighting}
\label{sec:sens}
\begin{figure}[!htb]
  \centering
  \includegraphics[width=0.62\textwidth]{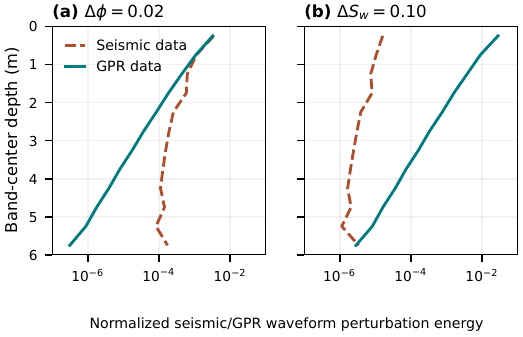}
  \caption{Depth-dependent sensitivities of seismic and GPR data to (a) porosity ($\Delta\phi=0.02$) and (b) water saturation ($\Delta\sw=0.10$), quantified by the normalized waveform perturbation energy. Perturbations are applied independently within successive 0.5-m-thick horizontal layers of the homogeneous initial model.}
  \label{fig:sens}
\end{figure}

Seismic and GPR data exhibit different sensitivities to porosity and water saturation with depth. To quantify these differences, we adopt a layer-based perturbation approach inspired by previous studies of sensitivity analysis, wavefield illumination, and depth of investigation (DOI) in geophysical inversion \citep{xia99,shin01,christiansen12}. We independently perturb porosity and water saturation within successive 0.5-m-thick horizontal layers of the homogeneous initial model. Let $F_j$ denote the forward operator incorporating petrophysical relationships and wave propagation, and $\mathbf{d}_j^{\mathrm{obs}}$ the observed waveforms, with $j=s$ for seismic data and $j=g$ for GPR data. For a water saturation perturbation within a layer centered at depth $z_b$, we define the normalized waveform perturbation energy as
\begin{equation}
E_j(z_b)=\frac{\left\|F_j(\phi_0,S_{w0}+\Delta\sw I_b)-F_j(\phi_0,S_{w0})\right\|_2^2}{\left\|\mathbf{d}_j^{\mathrm{obs}}\right\|_2^2},\label{eq:eng}
\end{equation}
where $\Delta\sw=0.1$ denotes the magnitude of the water saturation perturbation, and $I_b(x,z)$ is a binary mask that equals 1 within the perturbed layer centered at depth $z_b$ and zero elsewhere. We perform a similar sensitivity analysis for porosity using a perturbation of $\Delta\phi=0.02$. Figure~\ref{fig:sens} shows the depth-dependent sensitivities of seismic and GPR data to porosity and water saturation for the synthetic model described in Section~\ref{sec:synsetup}. The sensitivity of GPR data to water saturation decreases by approximately four orders of magnitude, from $2.79\times10^{-2}$ in the shallowest layer to $2.84\times10^{-6}$ in the deepest layer. In contrast, seismic data exhibit a more gradual decrease in sensitivity, from $1.60\times10^{-5}$ to $3.38\times10^{-6}$. To account for these differences, we weight the seismic and GPR gradients according to their relative sensitivities at each depth. Furthermore, we introduce a depth-dependent regularization term that penalizes deviations from the initial water saturation model in regions where both data types exhibit low sensitivity, following the principle of reference-model regularization in DOI analysis \citep{oldenburg99}.

\subsection{Joint Inversion Objective Function}
The total loss function of the proposed implicit joint FWI method of seismic and GPR data is given by
\begin{align}
\mathcal{J}(\bm{\theta}_\phi,\bm{\theta}_{\sw},\mathbf{c})&=D_s(\phi,\sw,\mathbf{c})+D_g(\phi,\sw,\mathbf{c})+\lambda R_a(\sw)+\gamma R_{\mathrm{TV}}(\phi,\sw),\nonumber\\
R_a(\sw)&=\left\langle [1-\eta(z)][\sw(x,z)-S_{w0}(x,z)]^2\right\rangle,\qquad
\eta(z)=\frac{E_s(z)+E_g(z)}{E_s(z)+E_g(z)+\epsilon},\label{eq:loss}
\end{align}
where $\phi=\phi(\mathbf{x};\bm{\theta}_\phi)$ and $\sw=\sw(\mathbf{x};\bm{\theta}_{\sw})$ denote the spatial distributions of porosity and water saturation parameterized by neural networks; $D_s$ and $D_g$ denote the seismic and GPR waveform misfit functions, respectively. $R_a$ is a depth-dependent regularization term that constrains water saturation deviations from its initial model, and $R_{\mathrm{TV}}$ is a joint total variation (TV) regularization term that promotes spatial consistency in the recovered porosity and water saturation models. The coefficients $\lambda$ and $\gamma$ control the relative contributions of the two regularization terms. The depth-dependent weighting factor $\eta(z)$ (with $\epsilon=10^{-4}$) characterizes the combined sensitivity of seismic and GPR data to water saturation. In regions of high sensitivity ($E_s+E_g\gg10^{-4}$), $\eta(z)$ approaches unity, allowing the observed waveforms to predominantly govern water saturation updates. Conversely, in regions of low sensitivity ($E_s+E_g\ll10^{-4}$), $\eta(z)$ approaches zero, strengthening the regularization and limiting deviations from the initial water saturation model $S_{w0}$. The angle brackets $\langle\cdot\rangle$ denote the spatial average over all subsurface grid cells of the GPR computational domain. We set $\lambda=0.1$ for the synthetic experiments. To suppress spurious spatial fluctuations while preserving sharp interfaces, we incorporate a joint TV regularization term \citep{song20}, defined as
\begin{equation}
R_{\mathrm{TV}}(\phi,\sw)=\left\langle\sqrt{\left\|\nabla\!\left(\frac{\phi}{0.1}\right)\right\|_2^2+\left\|\nabla\!\left(\frac{\sw}{0.25}\right)\right\|_2^2+\epsilon_{\mathrm{TV}}^2}-\epsilon_{\mathrm{TV}}\right\rangle,\label{eq:rtv}
\end{equation}
where $\nabla$ denotes the discrete first-order spatial difference operator, and the scaling factors $0.1$ and $0.25$ normalize the relative contributions of porosity and water saturation, respectively. A small smoothing constant $\epsilon_{\mathrm{TV}}=10^{-3}$ ensures differentiability at zero spatial gradients. We set $\gamma=0$ for the synthetic experiments and $\gamma=0.3$ for the field data inversion.

To mitigate cycle skipping in FWI, we formulate the seismic and GPR waveform misfit functions, $D_s$ and $D_g$ in Eq.~\ref{eq:loss}, using the multiscale structural similarity index (MS-SSIM). By comparing the local amplitude and structural characteristics of observed and simulated waveforms across multiple spatial and temporal scales, MS-SSIM reduces the dependence of waveform matching on pointwise amplitude differences. To balance the contributions of strong and weak arrivals, we first normalize each observed and simulated trace by its maximum absolute amplitude. For each data type $j\in\{s,g\}$, the normalized waveform is given by
\begin{equation}
\tilde{d}_j(t,r)=\frac{(P_j d_j)(t,r)}{\max_{t'}|(P_j d_j)(t',r)|+\epsilon_d},\label{eq:normtrace}
\end{equation}
where $P_j$ denotes common bandpass or gain processing applied to the observed and simulated waveforms of data type $j$, and $\epsilon_d=10^{-10}$ is a small constant preventing division by zero. The MS-SSIM waveform misfit function is then defined across $K$ 2-D Gaussian windows in the time--receiver plane using luminance $l_k$, contrast $c_k$, and structure $s_k$ terms:
\begin{align}
l_k&=\frac{2\mu_{x,k}\mu_{y,k}+C_1}{\mu_{x,k}^2+\mu_{y,k}^2+C_1},\qquad
c_k=\frac{2\sigma_{x,k}\sigma_{y,k}+C_2}{\sigma_{x,k}^2+\sigma_{y,k}^2+C_2},\qquad
s_k=\frac{\sigma_{xy,k}+C_3}{\sigma_{x,k}\sigma_{y,k}+C_3},\nonumber\\
D_j^{\mathrm{MS\text{-}SSIM}}&=1-\frac{1}{K}\sum_{k=1}^{K}\left\langle
l_k^{\alpha_k}(\tilde d_j^{\rm obs},\tilde d_j^{\rm syn})\,
c_k^{\beta_k}(\tilde d_j^{\rm obs},\tilde d_j^{\rm syn})\,
s_k^{\gamma_k}(\tilde d_j^{\rm obs},\tilde d_j^{\rm syn})\right\rangle,\label{eq:mssim}
\end{align}
where $\mu_{x,k}$ and $\mu_{y,k}$ are local Gaussian-weighted means of $\tilde d_j^{\rm obs}$ and $\tilde d_j^{\rm syn}$, $\sigma_{x,k}$ and $\sigma_{y,k}$ are local standard deviations, and $\sigma_{xy,k}$ is local cross-covariance at scale $k$; we set $\alpha_k=\beta_k=\gamma_k=1$ with stabilizing constants $C_1=(0.01)^2=10^{-4}$, $C_2=(0.03)^2=9\times10^{-4}$, and $C_3=C_2/2=4.5\times10^{-4}$. In this study, we use $K=5$ Gaussian windows with standard deviations of $\sigma_k\in\{0.75,1,1.25,1.5,2\}$ samples to capture waveform characteristics at different scales.

We use automatic differentiation \citep{song23} to compute the gradients of the seismic and GPR waveform misfit functions with respect to the neural-network weights $\bm{\theta}_\phi$ and $\bm{\theta}_{\sw}$, as well as the trainable petrophysical coefficients $\mathbf{c}$. The sensitivity-weighted waveform gradients and regularization gradients are backpropagated through the SIRENs to update the neural representations of porosity $\phi(\mathbf{x};\bm{\theta}_\phi)$ and water saturation $\sw(\mathbf{x};\bm{\theta}_{\sw})$. The petrophysical coefficients $\mathbf{c}$ are updated using the corresponding waveform misfit gradients without depth-dependent weighting. All trainable parameters are jointly optimized using the Adam optimizer.

\section{Synthetic Vadose-Zone Experiments}
\subsection{Synthetic Benchmark and Inversion Setup}
\label{sec:synsetup}
The synthetic benchmark spans a $30\times6$ m vadose-zone section in which four stratigraphic units with porosities $\phi=0.32, 0.25, 0.18$, and $0.06$ from top to bottom are separated by curved and dipping boundaries, as shown in Figure~\ref{fig:syn}a. Water saturation changes across horizontal interfaces at $1.2$, $3.5$, and $5.4$ m ($\sw=0.35, 0.60, 0.80$, and $0.90$), as shown in Figure~\ref{fig:syn}b. Inversions start from a homogeneous half-space $(\phi_0,S_{w0})=(0.26,0.55)$ with bounds $\phi\in(0.04,0.38)$ and $\sw\in(0.05,0.95)$, and true petrophysical coefficients $\rho_{\ma}=2550$ kg/m$^3$, $V_{S,\ma}=340$ m/s, $\phi_c=0.40$, $\varepsilon_{\ma}=4.6$, $\varepsilon_w=81$, $q=0.07$ S/m, $m=1.4$, and $n=1.13$.

Acquisition consists of 6 synthetic seismic SH-wave shot gathers recorded by 59 receivers at 0.5-m spacing (25-Hz Ricker source; $0.4$ s record at $0.2$ ms with a $0.12$-m spatial sampling interval) and 10 multi-offset GPR gathers from $x=1$ to $29$ m, each with 59 inward-facing receivers at offsets of $0.4$--$12$ m (100-MHz Ricker source; $204.8$ ns record at $0.08$ ns with a $0.04$-m spatial sampling interval). To mitigate the inverse crime, synthetic seismic and GPR data are generated using spatial and temporal discretizations twice as fine as those used for inversion and subsequently downsampled to match the inversion sampling intervals. To enhance the contribution of late arrivals, a quadratic time gain $(t/t_{\max})^2$ (where $t_{\max}=204.8$ ns is the GPR recording duration) is applied to observed and simulated GPR gathers in the loss function.

To investigate the respective contributions of neural parameterization and direct petrophysical coupling to inversion accuracy, we compare four inversion strategies by combining two model parameterizations (conventional grid-based and dual-frequency SIREN-based) with two petrophysical coupling strategies (indirect and direct, as defined in Section~\ref{sec:intro}). The resulting strategies are referred to as conventional indirect, SIREN-based indirect, conventional direct, and SIREN-based direct inversions. For the conventional indirect inversion, we follow the original sequential JPI workflow and retain its preconditioned conjugate gradient optimizer. Search directions are computed using the Polak--Ribi\`ere method, with horizontal Gaussian smoothing applied to the gradients to suppress subwavelength artifacts. A running root-mean-square (RMS) preconditioner balances gradient magnitudes across depths, and a parabolic line search determines the step length. The inversion terminates when the relative change in the objective function falls below 1\%. The remaining three inversion strategies are optimized using Adam for 400 iterations. We set the learning rate to $2\times10^{-4}$ for both SIREN-based inversions (with spatial frequency factors $(\omega_L,\omega_H)=(1,40)$). For the conventional direct inversion, we use learning rates of $0.1$ and $0.05$ for the $L_2$ and MS-SSIM misfit functions, respectively. The SIREN-based indirect inversion also incorporates the depth-dependent water saturation regularization described in Section~\ref{sec:sens}.

We quantify the accuracy of the recovered hydrological parameters, including porosity ($\phi$), water saturation ($\sw$), and volumetric water content ($\tvw$), using the root-mean-square error (RMSE). For the geophysical parameters, including shear-wave velocity ($V_S$), relative dielectric permittivity ($\er$), and electrical conductivity ($\sigma$), we use the normalized root-mean-square error (NRMSE). Both the synthetic and field inversions are executed on an Ubuntu 22.04 LTS (64-bit Linux) workstation equipped with an Intel Core i7-12700KF CPU (12 cores, 20 threads, 64 GB RAM) and a single NVIDIA GeForce RTX 4090 GPU (24 GB VRAM), running Python 3.10, PyTorch 2.5.1 (CUDA 12.4), Deepwave 0.1.0, and DeepGPR 0.1.3. On this workstation, the synthetic direct SIREN inversions take a total of $23.1$--$23.3$ min per 400-iteration run.

\subsection{Inversion Under Exact Petrophysical Coefficients}
\begin{figure}[!htb]
  \centering
  \includegraphics[width=0.96\textwidth]{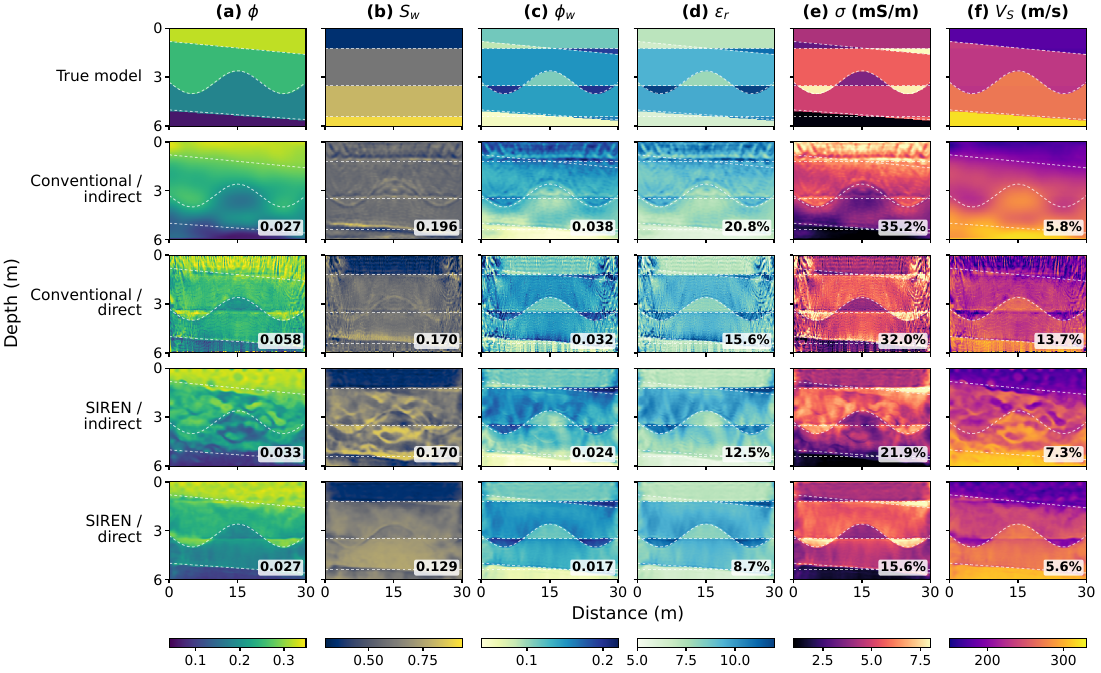}
  \caption{Synthetic benchmark with intersecting porosity and water saturation interfaces under exact petrophysical coefficients (MS-SSIM loss function) across hydrological parameters (a) porosity $\phi$, (b) water saturation $\sw$, and (c) volumetric water content $\tvw$, electromagnetic wave-propagation parameters (d) relative permittivity $\er$ and (e) bulk electrical conductivity $\sigma$, and seismic wave-propagation parameter (f) shear-wave velocity $V_S$. Thin white dashed curves mark the true porosity and water saturation interfaces. Corner badges report RMSE ($\phi$, $\sw$, $\tvw$) or NRMSE ($\er$, $\sigma$, $V_S$; three-seed means for SIREN rows). SIREN images show seed 0 at iteration 400.}
  \label{fig:syn}
\end{figure}
\begin{table}[!htb]
\centering
\caption{Inversion errors on the synthetic benchmark with intersecting porosity and water saturation interfaces under exact petrophysical coefficients. Hydrological parameters ($\phi$, $\sw$, and $\tvw=\phi\sw$) are reported as RMSE on the 0.04-m subsurface grid; seismic wave-propagation parameter $V_S$ and electromagnetic wave-propagation parameters $\er$ and $\sigma$ are reported as NRMSE. SIREN entries list means $\pm$ standard deviations across three initializations; bold values mark the lowest error under each waveform loss function.}
\label{tab:methods}
\small\setlength{\tabcolsep}{3.5pt}\renewcommand{\arraystretch}{1.15}
\resizebox{\linewidth}{!}{%
\begin{tabular}{@{}llrrrrrr@{}}
\toprule
\begin{tabular}[c]{@{}l@{}}Loss\\function\end{tabular} & \begin{tabular}[c]{@{}l@{}}Method/\\coupling\end{tabular} & $\phi$ & $\sw$ & $\tvw$ & $V_S$ (\%) & $\er$ (\%) & $\sigma$ (\%)\\
\midrule
$L_2$ & Conventional/indirect & 0.0422 & 0.2053 & 0.0396 & 8.0 & 21.6 & 37.4\\
 & Conventional/direct & 0.0379 & 0.1586 & 0.0350 & 9.7 & 18.2 & 34.2\\
 & SIREN/indirect & $0.0444{\pm}0.0014$ & $0.1706{\pm}0.0007$ & $0.0285{\pm}0.0006$ & $10.5{\pm}0.3$ & $14.1{\pm}0.3$ & $26.5{\pm}0.6$\\
 & SIREN/direct & \textbf{0.0333$\bm{\pm}$0.0003} & \textbf{0.1293$\bm{\pm}$0.0007} & \textbf{0.0195$\bm{\pm}$0.0003} & \textbf{7.2$\bm{\pm}$0.1} & \textbf{9.3$\bm{\pm}$0.2} & \textbf{18.0$\bm{\pm}$0.3}\\
\midrule
MS-SSIM & Conventional/indirect & 0.0274 & 0.1956 & 0.0385 & 5.8 & 20.8 & 35.2\\
 & Conventional/direct & 0.0583 & 0.1696 & 0.0320 & 13.7 & 15.6 & 32.0\\
 & SIREN/indirect & $0.0331{\pm}0.0028$ & $0.1704{\pm}0.0029$ & $0.0244{\pm}0.0015$ & $7.3{\pm}0.7$ & $12.5{\pm}0.7$ & $21.9{\pm}1.4$\\
 & SIREN/direct & \textbf{0.0269$\bm{\pm}$0.0007} & \textbf{0.1285$\bm{\pm}$0.0062} & \textbf{0.0171$\bm{\pm}$0.0006} & \textbf{5.6$\bm{\pm}$0.2} & \textbf{8.7$\bm{\pm}$0.4} & \textbf{15.6$\bm{\pm}$0.5}\\
\bottomrule
\end{tabular}}
\end{table}

When the petrophysical coefficients are known exactly, combining implicit neural representation with direct petrophysical coupling substantially improves volumetric water content, water saturation, and interface localization under both waveform loss functions (Figure~\ref{fig:syn}; Table~\ref{tab:methods}). Under the MS-SSIM loss function (Figure~\ref{fig:syn}), the direct SIREN achieves the lowest hydrological and geophysical parameter errors overall, cutting volumetric water content RMSE by $47\%$--$56\%$ relative to the conventional direct ($0.0320$) and conventional indirect ($0.0385$) inversions and lowering $\tvw$ and $\sw$ RMSE from $0.0244$ and $0.1704$ for the indirect SIREN. As shown across all six hydrological and geophysical parameters in Figure~\ref{fig:syn}, the direct SIREN resolves both the sinusoidal porosity interface in the middle of the synthetic subsurface model (reflected in $\phi$ and $V_S$) and the horizontal water saturation interface at $1.2$ m (reflected in $\sw$), accurately reproducing the wedge-shaped intersections in $\tvw$, $\er$, and $\sigma$ without imprinting stratigraphic curvature onto shallow water saturation. By contrast, conventional indirect inversion oversmooths the curved porosity interface and underestimates deep volumetric water content.

Consistent gains hold under the $L_2$ loss function. Replacing the conventional direct inversion with the direct SIREN reduces $\tvw$ RMSE from $0.0350$ to $0.0195$ and $\sw$ RMSE from $0.1586$ to $0.1293$, compared with $0.0285$ and $0.1706$ for the indirect SIREN. Adopting MS-SSIM over $L_2$ further reduces direct SIREN errors across every hydrological and geophysical parameter, lowering $\phi$ RMSE from $0.0333$ to $0.0269$, $V_S$ NRMSE from $7.2\%$ to $5.6\%$, and $\sigma$ NRMSE from $18.0\%$ to $15.6\%$.

\subsection{Inversion and Self-Calibration Under Inexact Petrophysical Coefficients}
\begin{figure}[!htb]
  \centering
  \includegraphics[width=0.96\textwidth]{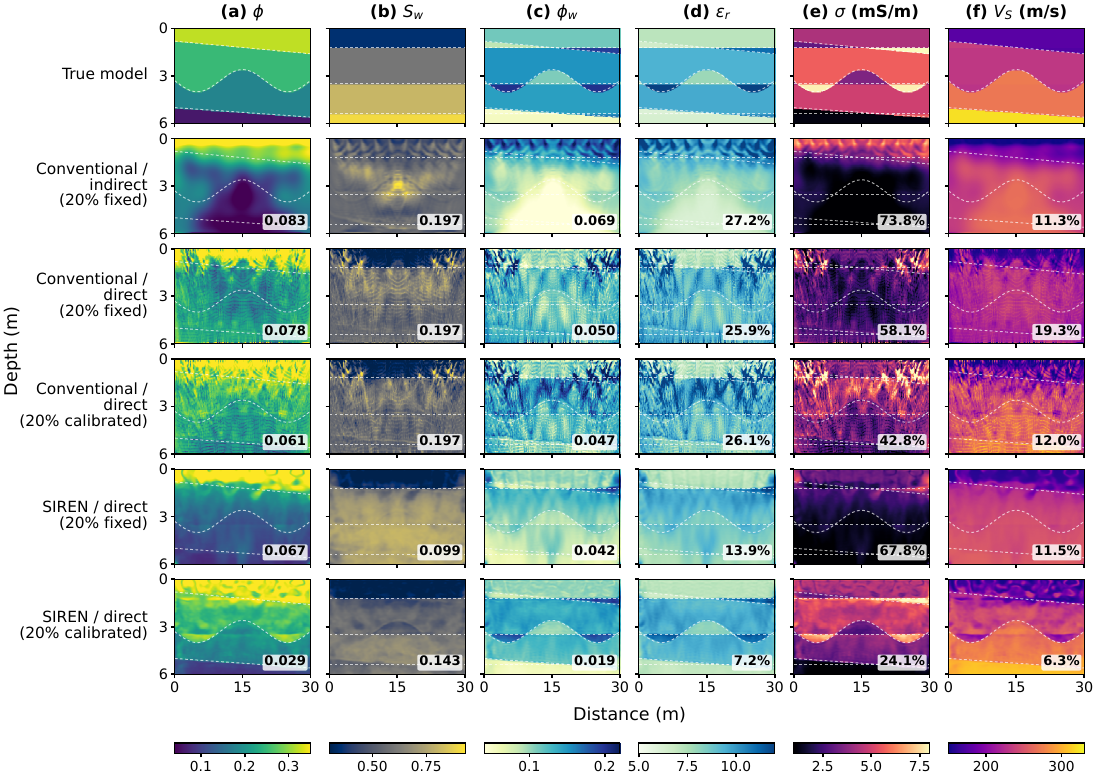}
  \caption{Synthetic benchmark with intersecting porosity and water saturation interfaces under simultaneous randomly signed $\pm20\%$ biases in all seven trainable petrophysical coefficients relative to their true values, comparing conventional and SIREN inversions with fixed biased petrophysical coefficients against joint petrophysical self-calibration across (a) $\phi$, (b) $\sw$, (c) $\tvw$, (d) $\er$, (e) $\sigma$, and (f) $V_S$. Corner badges report RMSE or NRMSE.}
  \label{fig:syncoef}
\end{figure}

To test inversion robustness when in situ petrophysical relationships are misspecified, the synthetic self-calibration experiments estimate all seven petrophysical coefficients ($\rho_{\ma}$, $V_{S,\ma}$, $\phi_c$, $\varepsilon_{\ma}$, $q$, $m$, and $n$) starting from simultaneous $\pm10\%$ and $\pm20\%$ biases in these seven trainable petrophysical coefficients relative to their true values ($\mathbf{c}_{\mathrm{init}}=(1\pm0.10)\,\mathbf{c}_{\mathrm{true}}$ and $\mathbf{c}_{\mathrm{init}}=(1\pm0.20)\,\mathbf{c}_{\mathrm{true}}$) with randomly assigned positive or negative signs. We compare inversions with fixed biased petrophysical coefficients to runs that jointly calibrate all seven bounded petrophysical coefficients (Figure~\ref{fig:syncoef} and Table~\ref{tab:coef}). Both the calibrated direct SIREN and conventional direct inversions use an Adam learning rate of $0.005$ for updating the seven petrophysical coefficients, while retaining separate learning rates of $2\times10^{-4}$ for the SIREN network weights and $0.05$ for the spatial porosity and water saturation fields in the conventional direct inversion.

\begin{table}[!htb]
\centering
\caption{Inversion errors under simultaneous randomly signed $\pm10\%$ and $\pm20\%$ biases in all seven trainable petrophysical coefficients ($\rho_{\ma}$, $V_{S,\ma}$, $\phi_c$, $\varepsilon_{\ma}$, $q$, $m$, and $n$) relative to their true values. SIREN entries report means $\pm$ standard deviations across three initializations; bold values mark the lowest error at each bias level.}
\label{tab:coef}
\small\setlength{\tabcolsep}{3.2pt}\renewcommand{\arraystretch}{1.15}
\resizebox{\linewidth}{!}{%
\begin{tabular}{@{}llcrrrrrr@{}}
\toprule
\begin{tabular}[c]{@{}l@{}}Coefficient\\bias\end{tabular} & \begin{tabular}[c]{@{}l@{}}Method/\\coupling\end{tabular} & \begin{tabular}[c]{@{}c@{}}Coefficient\\calibration\end{tabular} & $\phi$ & $\sw$ & $\tvw$ & $V_S$ (\%) & $\er$ (\%) & $\sigma$ (\%)\\
\midrule
$\pm10\%$ & Conventional/indirect & -- & 0.0404 & 0.2105 & 0.0489 & 8.2 & 25.4 & 49.2\\
 & Conventional/direct & -- & 0.0505 & 0.1820 & 0.0455 & 11.7 & 23.0 & 47.4\\
 & Conventional/direct & $\checkmark$ & 0.0509 & 0.1878 & 0.0450 & 12.1 & 23.8 & 46.4\\
 & SIREN/direct & -- & $0.0354{\pm}0.0009$ & \textbf{0.1100$\bm{\pm}$0.0030} & $0.0253{\pm}0.0005$ & $8.3{\pm}0.1$ & $10.2{\pm}0.2$ & $39.3{\pm}0.3$\\
 & SIREN/direct & $\checkmark$ & \textbf{0.0317$\bm{\pm}$0.0004} & $0.1382{\pm}0.0011$ & \textbf{0.0164$\bm{\pm}$0.0004} & \textbf{6.2$\bm{\pm}$0.1} & \textbf{7.4$\bm{\pm}$0.1} & \textbf{19.4$\bm{\pm}$0.4}\\
\midrule
$\pm20\%$ & Conventional/indirect & -- & 0.0830 & 0.1969 & 0.0690 & 11.3 & 27.2 & 73.8\\
 & Conventional/direct & -- & 0.0785 & 0.1969 & 0.0505 & 19.3 & 25.9 & 58.1\\
 & Conventional/direct & $\checkmark$ & 0.0612 & 0.1971 & 0.0467 & 12.0 & 26.1 & 42.8\\
 & SIREN/direct & -- & $0.0671{\pm}0.0005$ & \textbf{0.0987$\bm{\pm}$0.0019} & $0.0422{\pm}0.0004$ & $11.5{\pm}0.0$ & $13.9{\pm}0.3$ & $67.8{\pm}0.1$\\
 & SIREN/direct & $\checkmark$ & \textbf{0.0292$\bm{\pm}$0.0006} & $0.1426{\pm}0.0023$ & \textbf{0.0192$\bm{\pm}$0.0004} & \textbf{6.3$\bm{\pm}$0.3} & \textbf{7.2$\bm{\pm}$0.2} & \textbf{24.1$\bm{\pm}$0.5}\\
\bottomrule
\end{tabular}}
\par\vspace{3pt}
\parbox{\linewidth}{\raggedright\footnotesize Note. Checkmarks ($\checkmark$) indicate that all seven petrophysical coefficients are jointly calibrated during inversion; dashes (--) indicate that the biased petrophysical coefficients are held fixed.}
\end{table}

Under the $\pm20\%$ petrophysical coefficient bias (Figure~\ref{fig:syncoef} and Table~\ref{tab:coef}), both conventional baselines and the fixed-coefficient direct SIREN suffer severe systematic distortion: underestimating $V_{S,\ma}$ by $20\%$ forces anomalously low deep porosity to match seismic traveltimes, while the combined dielectric and conductivity biases strongly degrade volumetric water content and bulk electrical conductivity. Calibrating the seven petrophysical coefficients within the conventional direct inversion improves $V_S$ and $\sigma$, but severe high-wavenumber artifacts still keep $\phi$ and $\tvw$ errors high. By contrast, jointly calibrating the seven petrophysical coefficients within the direct SIREN restores clean stratigraphic layering and horizontal water saturation interfaces across all six hydrological and geophysical fields. Relative to the best-performing alternative method for each hydrological and geophysical parameter under the $\pm20\%$ bias (Table~\ref{tab:coef}), calibrated direct SIREN reduces errors by $52.3\%$ for $\phi$, $54.5\%$ for $\tvw$, $44.2\%$ for $V_S$, $48.2\%$ for $\er$, and $43.7\%$ for $\sigma$. Comparing Table~\ref{tab:coef} with Table~\ref{tab:methods} reveals a key practical advantage: even when all seven trainable petrophysical coefficients start with $\pm20\%$ biases and no laboratory calibration is available, simultaneous neural inversion of the subsurface 2-D distributions of $\phi(x,z)$ and $\sw(x,z)$ and the petrophysical coefficients remains substantially more accurate across every hydrological and geophysical metric than both conventional indirect JPI and conventional direct inversion supplied with exact laboratory-measured petrophysical coefficients under the $L_2$ loss function, lowering $\phi$, $\sw$, and $\tvw$ RMSEs by $23.0\%$, $10.1\%$, and $45.1\%$ relative to the best exact-coefficient conventional $L_2$ baseline.

\begin{figure}[!htb]
  \centering
  \includegraphics[width=0.96\textwidth]{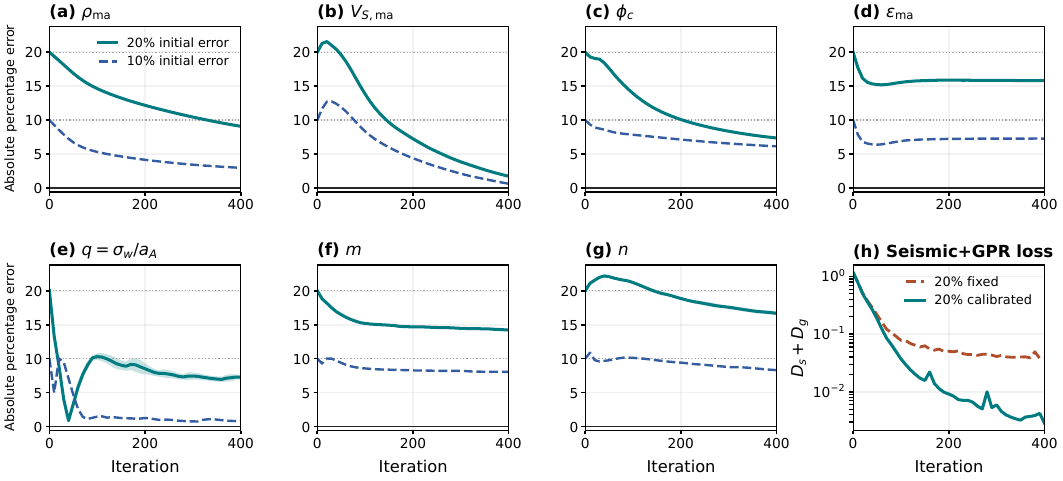}
  \caption{Training trajectories during petrophysical self-calibration: (a)--(g) absolute percentage error $100|\hat c/c_{\mathrm{true}}-1|$ of the seven petrophysical coefficients over 400 iterations starting from randomly signed $\pm20\%$ (solid line, three-seed mean; shading, $\pm1$ standard deviation) and $\pm10\%$ (dashed line, three-seed mean) initial errors; (h) total seismic and GPR waveform loss function $D_s+D_g$ for fixed versus jointly calibrated $20\%$ biased petrophysical coefficients.}
  \label{fig:traj}
\end{figure}

Figure~\ref{fig:traj} tracks the absolute percentage errors of all seven petrophysical coefficients and the total seismic and GPR waveform loss function across the 400 iterations. Petrophysical coefficients tightly coupled to dominant seismic shear-wave and electromagnetic wave speeds and conductive attenuation converge consistently toward their true values across all random seeds. Starting from a $\pm20\%$ petrophysical coefficient bias, the absolute percentage error in $V_{S,\ma}$ drops to $1.7\%$, and it drops to $0.6\%$ from a $\pm10\%$ petrophysical coefficient bias. Under the $\pm20\%$ petrophysical coefficient bias, the absolute percentage errors in $\rho_{\ma}$, $\phi_c$, and $q=\sigma_w/a_A$ decrease to $9.1\%$, $7.4\%$, and $7.3\%$, driving the total seismic and GPR waveform loss function $D_s+D_g$ down by an order of magnitude compared with fixed biased petrophysical coefficients (Figure~\ref{fig:traj}h). Conversely, $\varepsilon_{\ma}$, $m$, and $n$ have final absolute percentage errors of $15.8\%$, $14.2\%$, and $16.7\%$ under the $\pm20\%$ petrophysical coefficient bias, accompanied by an increase in $\sw$ RMSE from $0.0987$ to $0.1426$ even as $\tvw$ improves from $0.0422$ to $0.0192$. In the logarithmic form of Archie's law $\log\sigma=\log q+m\log\phi+n\log\sw$, shifts in $(m,n)$ can compensate for shifts in $\sw$ and yield similar $\sigma$. In this test, $\tvw$ was recovered more accurately even as $\sw$ moved farther from its true value, illustrating the limits of resolving the water saturation and Archie exponent terms separately.

\section{Field Application at the Rheinstetten Vadose-Zone Test Site}
\label{sec:field}
\subsection{Site Setup and Data Processing}
\begin{figure}[!htb]
    \centering
    \includegraphics[width=0.92\textwidth]{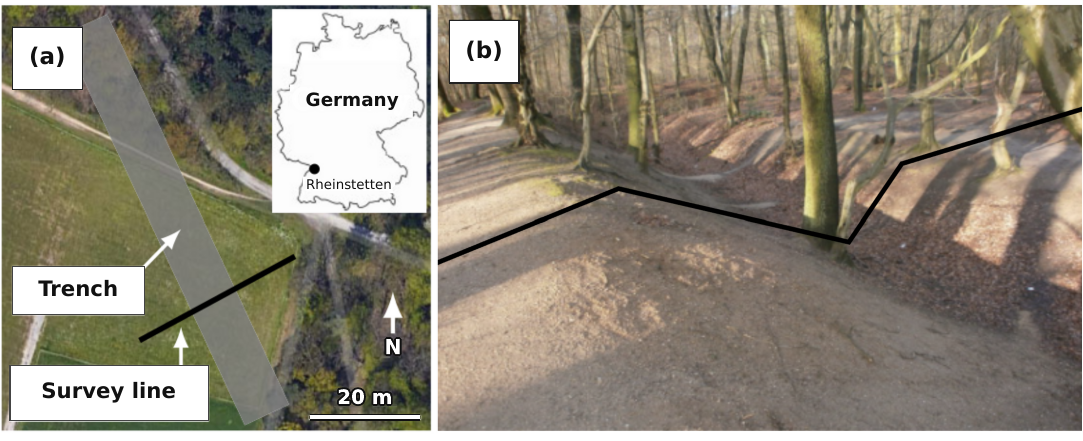}
    \caption{Overview of the Rheinstetten vadose-zone test site (adapted from Fig.~3 of \protect\citet{qin24}): (a) aerial view of the test site showing the backfilled Ettlinger Line defensive trench, the seismic and GPR survey line, and the site location in Germany; (b) photograph of an unbackfilled segment of the historic defensive trench in the adjacent forest, where the black profile illustrates its characteristic V-shaped cross-sectional geometry.}
    \label{fig:site}
  \end{figure}

The September 2021 Rheinstetten survey crosses the backfilled Ettlinger Line defensive trench cut into unsaturated Pleistocene fluvial sands and gravels in Germany (Figure~\ref{fig:site}a). An unbackfilled segment of the historic defensive trench preserved in the adjacent forest directly reveals its characteristic V-shaped cross-sectional geometry (Figure~\ref{fig:site}b). Relative to undisturbed host sediments, the looser trench backfill forms a meter-scale vadose-zone anomaly with high porosity and low shear-wave velocity. Using the preprocessed records and 1-D laterally homogeneous initial subsurface models from the WAVE-Inversion release \citep{qindata}, the field dataset comprises 12 seismic shot gathers dominated by seismic Love waves and recorded on 44 geophones ($528$ traces; $0.5$ s duration at $0.2$ ms on a $417\times50$ solver grid at $0.12$-m spacing) and 18 wide-angle multi-offset GPR gathers ($163.84$ ns duration at $0.08$ ns on a $1130\times150$ subsurface solver grid plus $25$ air rows at $0.04$-m spacing). For field processing, we restrict GPR gathers to source--receiver offsets $\le8$ m ($1691$ traces) to retain high signal-to-noise ratio electromagnetic arrivals, omit late-time amplitude gain so late-time ambient noise is not amplified, and invert across five progressive bandpass stages with lower corners at $5$ Hz and $5$ MHz and upper corners advancing through $\{20,35,45,60,80\}$ Hz (seismic) and $\{30,40,50,70,100\}$ MHz (GPR).

\begin{figure}[!htb]
    \centering
    \includegraphics[width=0.80\textwidth]{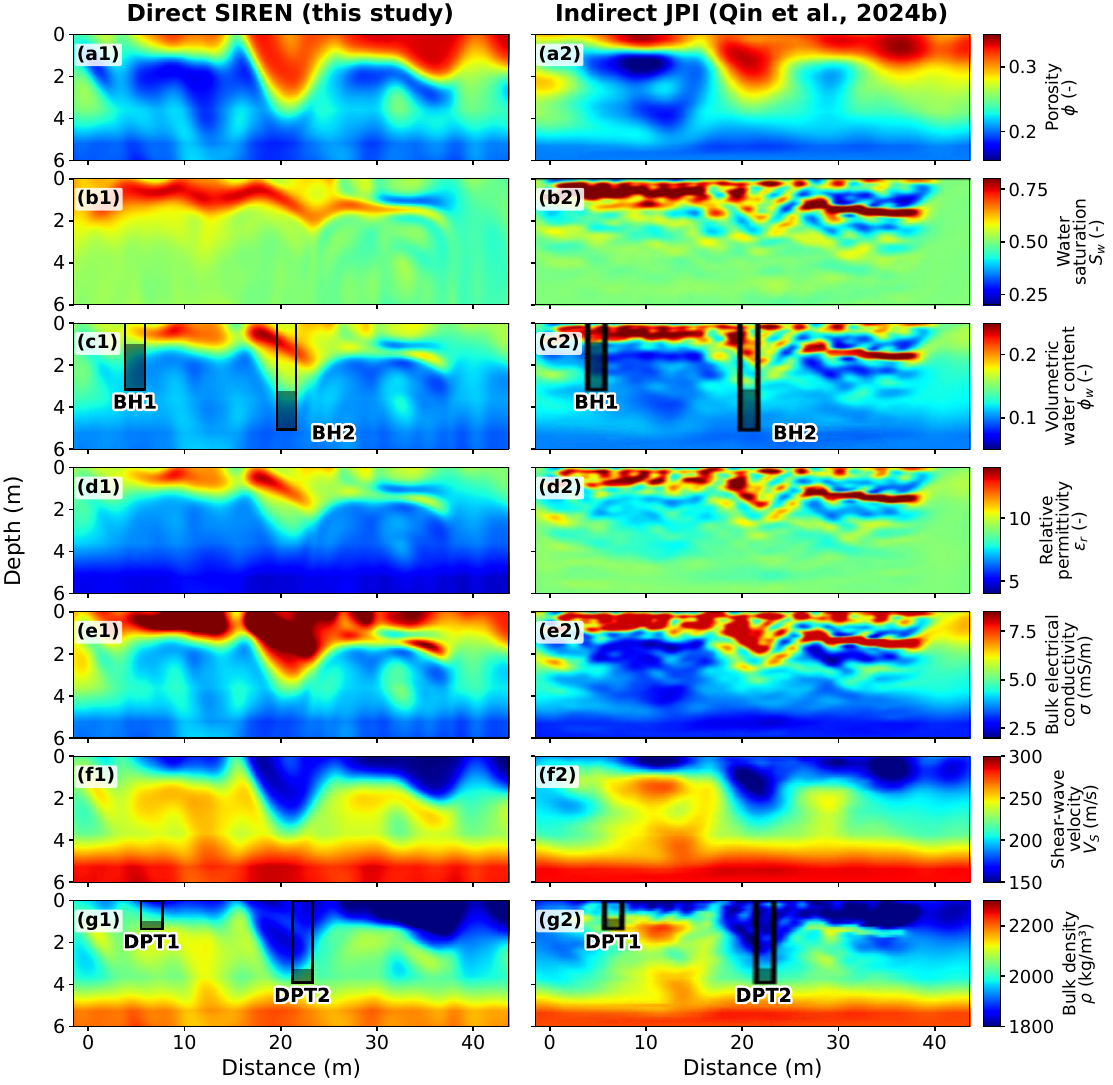}
    \vspace{-6pt}
    \caption{Rheinstetten vadose-zone field FWI results on the 0.04-m evaluation grid: left column (a1--g1), direct SIREN inversion with jointly calibrated petrophysical coefficients; right column (a2--g2), published conventional indirect JPI sections adapted from Figs.~4 and 5 of \protect\citet{qin24}. The source panels were cropped and relabeled. Both columns use the same color scales for hydrological parameters (a) $\phi$, (b) $\sw$, and (c) $\tvw$, electromagnetic wave-propagation parameters (d) $\er$ and (e) $\sigma$, and seismic wave-propagation parameters (f) $V_S$ and (g) $\rho$. Rectangular logs overlaid on $\tvw$ (c1, c2) and $\rho$ (g1, g2) indicate gravimetric water content logs from boreholes BH1 and BH2 and dynamic probing logs from DPT1 and DPT2, respectively, with transparent upper segments indicating wetter or looser soil above shaded drier or compacted intervals.}
    \label{fig:field}
  \end{figure}

At the beginning of each bandpass stage, per-shot source wavelets are estimated across the full band via stabilized Wiener deconvolution ($10^{-3}$ spectral water level), followed by 20 Adam updates per stage (100 iterations total) with $\gamma=0.3$ joint TV penalty, hydrological state bounds $\phi\in(0.04,0.36)$ and $\sw\in(0.09,0.91)$, and a smooth $300$-m/s upper cap on $V_S$. For the field application, all seven petrophysical parameters are jointly trained alongside the two SIRENs at an Adam learning rate of $2\times10^{-3}$. Starting from the site-derived 1-D reference profiles $\rho_{\ma}(z)$, $V_{S,\ma}(z)$, $\varepsilon_{\ma}(z)$, and $q(z)$ inverted from Eqs.~\ref{eq:crim}--\ref{eq:sh} on the site 1-D initial subsurface models, we introduce four trainable global scale factors $(s_\rho,s_{V_S},s_\varepsilon,s_q)$ initialized at unity (with bounds $(0.7,1.3)$ for $s_\rho$, $s_{V_S}$, and $s_\varepsilon$, and log-bounded $(0.5,2.0)$ for $s_q$) together with the three trainable scalar coefficients $\phi_c\in(0.36,0.60)$, $m\in(1.0,3.0)$, and $n\in(0.5,3.0)$ initialized at $\phi_c=0.40$, $m=1.40$, and $n=1.13$. Both SIRENs use spatial frequency factors $(\omega_L,\omega_H)=(1,12)$; the porosity SIREN uses a cosine-decayed Adam learning rate from $2.5\times10^{-4}$ to $1.2\times10^{-4}$, whereas the water saturation SIREN uses a constant learning rate of $0.9\times10^{-4}$. To limit shallow electromagnetic overprinting onto porosity and suppress deep low-illumination drift, GPR-to-porosity gradients are scaled by $0.20$ with a seismic data gradient share of $0.70$, and depth-dependent low-sensitivity anchoring to the 1-D initial model is applied to both water saturation ($\lambda_{\sw}=2.0$, weighted by $1-\eta_{\sw}(z)$) and porosity ($\lambda_\phi=60.0$, weighted by $[1-\eta_\phi(z)]^2$). In the notation of Eq.~\ref{eq:mssim}, the field MS-SSIM constants are $C_1=10^{-6}$, $C_2=10^{-5}$, and $C_3=C_2/2$. The FWI result in Figure~\ref{fig:field} uses all 12 seismic shots and 18 GPR gathers. In the same computing environment, the field inversion averaged $2.09$ s per iteration and took $3.49$ min for 100 iterations.

\subsection{Comparison With Published Conventional Indirect JPI and Borehole and Dynamic Probing Logs}
Figure~\ref{fig:field} compares the direct SIREN FWI results with the published conventional indirect JPI sections on the same color scale. Both inversions recover a shallow layer with elevated volumetric water content and central trench backfill characterized by high porosity, low bulk density, and low shear-wave velocity $V_S$. Compared with the conventional indirect JPI sections, the direct SIREN inversion delineates a cleaner, more coherent downward-tapering V-shaped trench across porosity, shear-wave velocity, and bulk density (Figures~\ref{fig:field}a1, \ref{fig:field}f1, and \ref{fig:field}g1), closely matching the cross-sectional geometry of the unbackfilled historic trench observed in Figure~\ref{fig:site}b. In the upper $2$ m, the direct SIREN sections also exhibit fewer fragmented small-scale fluctuations in water saturation, volumetric water content, relative permittivity, and bulk electrical conductivity (Figures~\ref{fig:field}b1--\ref{fig:field}e1 versus \ref{fig:field}b2--\ref{fig:field}e2), producing a more laterally continuous shallow water-rich cover and a more clearly defined dipping wetter layer east of the trench.

The inverted structures agree qualitatively with the independent borehole (BH1, BH2) and dynamic probing (DPT1, DPT2) logs overlaid in Figures~\ref{fig:field}c1 and \ref{fig:field}g1. Outside the trench near BH1 and DPT1, volumetric water content, relative permittivity, and bulk electrical conductivity decrease beneath the shallow cover while bulk density increases, consistent with drier, compacted host sediments. Around BH2 and DPT2, the inverted V-shaped backfill displays higher porosity and volumetric water content together with lower bulk density and shear-wave velocity extending down to roughly $3$ m, in line with the trench base identified by the borehole and probing logs. Throughout the joint inversion, all seven trainable petrophysical parameters evolve smoothly and remain close to the site-derived 1-D reference model.

To check out-of-sample seismic SH-wave prediction, we repeat the field inversion across seeds 0--2 using 10 seismic shots and all 18 GPR gathers, withholding shots 248 ($x=14.46$ m) and 286 ($x=26.46$ m) and calibrating their wavelets on near-offset traces ($\le6$ m) separately for the initial and final models. On the 48 cross-trench traces at offsets $>6$ m straddling $x=21$ m, the ratio of final to initial summed squared seismic residuals in the $5$--$80$ Hz band is $0.55\pm0.04$ (mean $\pm$ sample standard deviation across seeds), confirming that the inverted V-shaped trench consistently improves out-of-sample cross-trench waveform prediction.

\section{Discussion}
The proposed implicit joint FWI framework combines the complementary sensitivities of seismic and GPR waveforms through direct petrophysical coupling. By independently representing porosity and water saturation with continuous neural functions, the framework accommodates distinct and intersecting interfaces while allowing both wavefield solvers to evaluate the hydrological parameters directly on their respective computational grids. This parameterization also provides implicit regularization that suppresses spurious small-scale fluctuations. Compared with conventional direct and indirect inversions, the proposed method reduces the RMSE of volumetric water content by approximately $44\%$--$56\%$ in the synthetic experiments (Table~\ref{tab:methods}). The field results further demonstrate its ability to distinguish high-porosity trench backfill from a shallow layer with elevated volumetric water content (Figure~\ref{fig:field}), highlighting its potential for characterizing vadose-zone heterogeneity and soil water storage.

A further advantage of the proposed framework is its ability to jointly calibrate uncertain petrophysical coefficients while reconstructing spatially varying hydrological parameters. By incorporating these coefficients as trainable variables into the differentiable inversion framework, we exploit seismic and GPR waveform information to reduce the dependence on prior laboratory calibration. In the synthetic experiment with initial biases of $\pm20\%$ in all seven coefficients, self-calibration reduced the RMSEs of porosity and volumetric water content by $56.5\%$ and $54.5\%$, respectively, relative to the corresponding inversion with fixed biased coefficients (Table~\ref{tab:coef}). However, trade-offs between the Archie exponents and water saturation persisted, indicating that improved estimates of volumetric water content do not necessarily guarantee accurate recovery of individual petrophysical coefficients or water saturation.

Practical applications require careful consideration of the initial values and permissible ranges of petrophysical coefficients. Given the nonlinear relationships between hydrological and geophysical parameters, poorly constrained coefficients may introduce additional nonuniqueness and lead to compensating errors during joint inversion. Whenever available, site-specific information from laboratory measurements, borehole logs, and geological surveys should be used to establish physically plausible initial values and bounds for each coefficient. Coefficients with limited waveform sensitivity can be fixed or constrained within narrower ranges to improve inversion stability. In the present field application, we initialized the petrophysical coefficients from site-specific initial models and jointly updated them during inversion, obtaining stable, modest refinements consistent with the field waveforms. Further field investigations with independent laboratory hydrological and petrophysical measurements are nevertheless needed to validate the absolute accuracy of jointly calibrated coefficients under realistic subsurface conditions.

\section{Conclusions}
We developed a novel implicit joint full-waveform inversion framework for estimating vadose-zone porosity and volumetric water content from seismic and GPR data. By integrating independent implicit neural representations with differentiable petrophysical relationships, the proposed method exploits the complementary sensitivities of both data types, accommodates different computational grid resolutions, and enables simultaneous estimation of hydrological parameters and uncertain petrophysical coefficients. Synthetic experiments demonstrate that the proposed method better resolves intersecting porosity and water saturation interfaces and reduces the RMSE of volumetric water content by approximately $44\%$--$56\%$ compared with conventional direct and indirect inversions. Even with initial biases of $\pm20\%$ in all seven petrophysical coefficients, joint self-calibration achieves more accurate volumetric water content estimates than conventional inversions using exact coefficients. Application to field data from Rheinstetten, Germany, with joint petrophysical coefficient calibration enabled, successfully delineates the high-porosity trench backfill and the overlying water-rich layer, yielding subsurface structures consistent with borehole and dynamic probing observations. These results demonstrate the potential of implicit joint FWI for high-resolution, noninvasive characterization of vadose-zone hydraulic properties and soil water storage.

\section*{Acknowledgments}
We thank T. Qin, T. Bohlen, and Y. Pan for making the Rheinstetten field seismic and GPR dataset and initial subsurface models publicly available. This work was supported by the National Key Research and Development Program of China under Grant 2023YFC3707901.

\section*{Open Research Statement}
The Rheinstetten seismic and GPR field recordings, initial subsurface models, and WAVE preprocessing files are available from the Karlsruhe Institute of Technology repository \citep{qindata} at \doilink{10.35097/1709}. Seismic and electromagnetic wavefield modeling and automatic differentiation use the PyTorch-based packages Deepwave v0.1.0 and DeepGPR v0.1.3 \citep{deepgprsoftware}. The source code supporting the findings of this study will be made publicly available upon acceptance of the manuscript.

\section*{Conflict of Interest}
The authors declare there are no conflicts of interest for this manuscript.

\bibliographystyle{plainnat}
\bibliography{references}

\begin{thebibliography}{65}
\providecommand{\natexlab}[1]{#1}
\providecommand{\url}[1]{\texttt{#1}}
\expandafter\ifx\csname urlstyle\endcsname\relax
  \providecommand{\doi}[1]{doi: #1}\else
  \providecommand{\doi}{doi: \begingroup \urlstyle{rm}\Url}\fi

\bibitem[Abubakar et~al.(2012)Abubakar, Gao, Habashy, and Liu]{abubakar}
A.~Abubakar, G.~Gao, T.~M. Habashy, and J.~Liu.
\newblock Joint inversion approaches for geophysical electromagnetic and
  elastic full-waveform data.
\newblock \emph{Inverse Problems}, 28\penalty0 (5):\penalty0 055016, 2012.
\newblock \doi{10.1088/0266-5611/28/5/055016}.

\bibitem[Archie(1942)]{archie}
G.~E. Archie.
\newblock The electrical resistivity log as an aid in determining some
  reservoir characteristics.
\newblock \emph{Transactions of the AIME}, 146\penalty0 (1):\penalty0 54--62,
  1942.
\newblock \doi{10.2118/942054-G}.

\bibitem[Binley et~al.(2015)Binley, Hubbard, Huisman, Revil, Robinson, Singha,
  and Slater]{binley15}
A.~Binley, S.~S. Hubbard, J.~A. Huisman, A.~Revil, D.~A. Robinson, K.~Singha,
  and L.~D. Slater.
\newblock The emergence of hydrogeophysics for improved understanding of
  subsurface processes over multiple scales.
\newblock \emph{Water Resources Research}, 51\penalty0 (6):\penalty0
  3837--3866, 2015.
\newblock \doi{10.1002/2015WR017016}.

\bibitem[Birchak et~al.(1974)Birchak, Gardner, Hipp, and Victor]{birchak}
J.~R. Birchak, C.~G. Gardner, J.~E. Hipp, and J.~M. Victor.
\newblock High dielectric constant microwave probes for sensing soil moisture.
\newblock \emph{Proceedings of the IEEE}, 62\penalty0 (1):\penalty0 93--98,
  1974.
\newblock \doi{10.1109/PROC.1974.9388}.

\bibitem[Bohlen(2002)]{bohlen02}
T.~Bohlen.
\newblock Parallel 3-{D} viscoelastic finite difference seismic modelling.
\newblock \emph{Computers \& Geosciences}, 28\penalty0 (8):\penalty0 887--899,
  2002.
\newblock \doi{10.1016/S0098-3004(02)00006-7}.

\bibitem[Busch et~al.(2012)Busch, van~der Kruk, Bikowski, and
  Vereecken]{busch12}
S.~Busch, J.~van~der Kruk, J.~Bikowski, and H.~Vereecken.
\newblock Quantitative conductivity and permittivity estimation using
  full-waveform inversion of on-ground {GPR} data.
\newblock \emph{Geophysics}, 77\penalty0 (6):\penalty0 H79--H91, 2012.
\newblock \doi{10.1190/geo2012-0045.1}.

\bibitem[Busch et~al.(2013)Busch, Weiherm{\"u}ller, Huisman, Steelman, Endres,
  Vereecken, and van~der Kruk]{busch13}
S.~Busch, L.~Weiherm{\"u}ller, J.~A. Huisman, C.~M. Steelman, A.~L. Endres,
  H.~Vereecken, and J.~van~der Kruk.
\newblock Coupled hydrogeophysical inversion of time-lapse surface {GPR} data
  to estimate hydraulic properties of a layered subsurface.
\newblock \emph{Water Resources Research}, 49\penalty0 (12):\penalty0
  8480--8494, 2013.
\newblock \doi{10.1002/2013WR013992}.

\bibitem[Christiansen and Auken(2012)]{christiansen12}
A.~V. Christiansen and E.~Auken.
\newblock A global measure for depth of investigation.
\newblock \emph{Geophysics}, 77\penalty0 (4):\penalty0 WB171--WB177, 2012.
\newblock \doi{10.1190/geo2011-0393.1}.

\bibitem[Day-Lewis et~al.(2005)Day-Lewis, Singha, and Binley]{daylewis05}
F.~D. Day-Lewis, K.~Singha, and A.~M. Binley.
\newblock Applying petrophysical models to radar travel time and electrical
  resistivity tomograms: Resolution-dependent limitations.
\newblock \emph{Journal of Geophysical Research: Solid Earth}, 110\penalty0
  (B8):\penalty0 B08206, 2005.
\newblock \doi{10.1029/2004JB003569}.

\bibitem[Doetsch et~al.(2010)Doetsch, Linde, Coscia, Greenhalgh, and
  Green]{doetsch10}
J.~Doetsch, N.~Linde, I.~Coscia, S.~A. Greenhalgh, and A.~G. Green.
\newblock Zonation for 3{D} aquifer characterization based on joint inversions
  of multimethod crosshole geophysical data.
\newblock \emph{Geophysics}, 75\penalty0 (6):\penalty0 G53--G64, 2010.
\newblock \doi{10.1190/1.3496476}.

\bibitem[Du et~al.(2024)Du, Sun, Jia, Wang, and Liu]{du24}
B.~Du, J.~Sun, A.~Jia, N.~Wang, and H.~Liu.
\newblock Physics-informed robust and implicit full waveform inversion without
  prior and low-frequency information.
\newblock \emph{IEEE Transactions on Geoscience and Remote Sensing},
  62:\penalty0 Article 5918712, 2024.
\newblock \doi{10.1109/TGRS.2024.3416547}.

\bibitem[Ernst et~al.(2007)Ernst, Green, Maurer, and Holliger]{ernst07}
J.~R. Ernst, A.~G. Green, H.~Maurer, and K.~Holliger.
\newblock Application of a new 2{D} time-domain full-waveform inversion scheme
  to crosshole radar data.
\newblock \emph{Geophysics}, 72\penalty0 (5):\penalty0 J53--J64, 2007.
\newblock \doi{10.1190/1.2761848}.

\bibitem[Gallardo and Meju(2004)]{gallardo04}
L.~A. Gallardo and M.~A. Meju.
\newblock Joint two-dimensional {DC} resistivity and seismic travel time
  inversion with cross-gradients constraints.
\newblock \emph{Journal of Geophysical Research: Solid Earth}, 109\penalty0
  (B3):\penalty0 B03311, 2004.
\newblock \doi{10.1029/2003JB002716}.

\bibitem[Gassmann(1951)]{gassmann}
F.~Gassmann.
\newblock {{\"U}ber die Elastizit{\"a}t por{\"o}ser Medien}.
\newblock \emph{Vierteljahrsschrift der Naturforschenden Gesellschaft in
  Z\"urich}, 96:\penalty0 1--23, 1951.

\bibitem[Gueting et~al.(2017)Gueting, Vienken, Klotzsche, van~der Kruk,
  Vanderborght, Caers, Vereecken, and Englert]{gueting17}
N.~Gueting, T.~Vienken, A.~Klotzsche, J.~van~der Kruk, J.~Vanderborght,
  J.~Caers, H.~Vereecken, and A.~Englert.
\newblock High resolution aquifer characterization using crosshole {GPR}
  full-waveform tomography: Comparison with direct-push and tracer test data.
\newblock \emph{Water Resources Research}, 53\penalty0 (1):\penalty0 49--72,
  2017.
\newblock \doi{10.1002/2016WR019498}.

\bibitem[Haber and Oldenburg(1997)]{haber97}
E.~Haber and D.~Oldenburg.
\newblock Joint inversion: A structural approach.
\newblock \emph{Inverse Problems}, 13\penalty0 (1):\penalty0 63--77, 1997.
\newblock \doi{10.1088/0266-5611/13/1/006}.

\bibitem[He et~al.(2026a)He, Song, Alkhalifah, Chen, Liu, and Liu]{he26tgrs}
L.~He, C.~Song, T.~Alkhalifah, T.~Chen, T.~Liu, and C.~Liu.
\newblock {M-SSIM-3DIFWI}: 3-{D} implicit full waveform inversion based on the
  multiscale structural similarity.
\newblock \emph{IEEE Transactions on Geoscience and Remote Sensing},
  64:\penalty0 5912215, 2026a.
\newblock \doi{10.1109/TGRS.2026.3704938}.

\bibitem[He et~al.(2026b)He, Song, and Liu]{he26geoph}
L.~He, C.~Song, and C.~Liu.
\newblock {SSIM-FWI}: Full-waveform inversion based on multiscale structural
  similarity index measure.
\newblock \emph{Geophysics}, 91\penalty0 (5):\penalty0 R225--R243, 2026b.
\newblock \doi{10.1190/geo-2025-0477}.

\bibitem[He and Wang(2021)]{hewang21}
Q.~He and Y.~Wang.
\newblock Reparameterized full-waveform inversion using deep neural networks.
\newblock \emph{Geophysics}, 86\penalty0 (1):\penalty0 V1--V13, 2021.
\newblock \doi{10.1190/geo2019-0382.1}.

\bibitem[Huisman et~al.(2003)Huisman, Hubbard, Redman, and Annan]{huisman03}
J.~A. Huisman, S.~S. Hubbard, J.~D. Redman, and A.~P. Annan.
\newblock Measuring soil water content with ground penetrating radar: A review.
\newblock \emph{Vadose Zone Journal}, 2\penalty0 (4):\penalty0 476--491, 2003.
\newblock \doi{10.2136/vzj2003.4760}.

\bibitem[Klenk et~al.(2015)Klenk, Jaumann, and Roth]{klenk15}
P.~Klenk, S.~Jaumann, and K.~Roth.
\newblock Quantitative high-resolution observations of soil water dynamics in a
  complicated architecture using time-lapse ground-penetrating radar.
\newblock \emph{Hydrology and Earth System Sciences}, 19\penalty0 (3):\penalty0
  1125--1139, 2015.
\newblock \doi{10.5194/hess-19-1125-2015}.

\bibitem[Klotzsche et~al.(2014)Klotzsche, van~der Kruk, Bradford, and
  Vereecken]{klotzsche14}
A.~Klotzsche, J.~van~der Kruk, J.~Bradford, and H.~Vereecken.
\newblock Detection of spatially limited high-porosity layers using crosshole
  {GPR} signal analysis and full-waveform inversion.
\newblock \emph{Water Resources Research}, 50\penalty0 (8):\penalty0
  6966--6985, 2014.
\newblock \doi{10.1002/2013WR015177}.

\bibitem[Klotzsche et~al.(2018)Klotzsche, Jonard, Looms, van~der Kruk, and
  Huisman]{klotzsche18}
A.~Klotzsche, F.~Jonard, M.~C. Looms, J.~van~der Kruk, and J.~A. Huisman.
\newblock Measuring soil water content with ground penetrating radar: A decade
  of progress.
\newblock \emph{Vadose Zone Journal}, 17\penalty0 (1):\penalty0 180052, 2018.
\newblock \doi{10.2136/vzj2018.03.0052}.

\bibitem[Klotzsche et~al.(2019)Klotzsche, Vereecken, and van~der
  Kruk]{klotzsche19}
A.~Klotzsche, H.~Vereecken, and J.~van~der Kruk.
\newblock Review of crosshole ground-penetrating radar full-waveform inversion
  of experimental data: Recent developments, challenges, and pitfalls.
\newblock \emph{Geophysics}, 84\penalty0 (6):\penalty0 H13--H28, 2019.
\newblock \doi{10.1190/geo2018-0597.1}.

\bibitem[Kowalsky et~al.(2005)Kowalsky, Finsterle, Peterson, Hubbard, Rubin,
  Majer, Ward, and Gee]{kowalsky05}
M.~B. Kowalsky, S.~Finsterle, J.~Peterson, S.~Hubbard, Y.~Rubin, E.~Majer,
  A.~Ward, and G.~Gee.
\newblock Estimation of field-scale soil hydraulic and dielectric parameters
  through joint inversion of {GPR} and hydrological data.
\newblock \emph{Water Resources Research}, 41\penalty0 (11):\penalty0 W11425,
  2005.
\newblock \doi{10.1029/2005WR004237}.

\bibitem[Lambot et~al.(2004)Lambot, Slob, van~den Bosch, Stockbroeckx, Scheers,
  and Vanclooster]{lambot04}
S.~Lambot, E.~C. Slob, I.~van~den Bosch, B.~Stockbroeckx, B.~Scheers, and
  M.~Vanclooster.
\newblock Estimating soil electric properties from monostatic
  ground-penetrating radar signal inversion in the frequency domain.
\newblock \emph{Water Resources Research}, 40\penalty0 (4):\penalty0 W04205,
  2004.
\newblock \doi{10.1029/2003WR002095}.

\bibitem[Lavou\'e et~al.(2014)Lavou\'e, Brossier, M\'etivier, Garambois, and
  Virieux]{lavoue}
F.~Lavou\'e, R.~Brossier, L.~M\'etivier, S.~Garambois, and J.~Virieux.
\newblock Two-dimensional permittivity and conductivity imaging by full
  waveform inversion of multioffset {GPR} data: A frequency-domain quasi-newton
  approach.
\newblock \emph{Geophysical Journal International}, 197\penalty0 (1):\penalty0
  248--268, 2014.
\newblock \doi{10.1093/gji/ggt528}.

\bibitem[Linde and Doetsch(2016)]{lindedoetsch16}
N.~Linde and J.~Doetsch.
\newblock Joint inversion in hydrogeophysics and near-surface geophysics.
\newblock In M.~Moorkamp, P.~G. Leli{\`e}vre, N.~Linde, and A.~Khan, editors,
  \emph{Integrated Imaging of the Earth: Theory and Applications}, pages
  117--135. John Wiley \& Sons, 2016.
\newblock \doi{10.1002/9781118929063.ch7}.

\bibitem[Linde et~al.(2006)Linde, Binley, Tryggvason, Pedersen, and
  Revil]{linde06}
N.~Linde, A.~Binley, A.~Tryggvason, L.~B. Pedersen, and A.~Revil.
\newblock Improved hydrogeophysical characterization using joint inversion of
  cross-hole electrical resistance and ground-penetrating radar traveltime
  data.
\newblock \emph{Water Resources Research}, 42\penalty0 (12):\penalty0 W12404,
  2006.
\newblock \doi{10.1029/2006WR005131}.

\bibitem[Linde et~al.(2017)Linde, Ginsbourger, Irving, Nobile, and
  Doucet]{linde17}
N.~Linde, D.~Ginsbourger, J.~Irving, F.~Nobile, and A.~Doucet.
\newblock On uncertainty quantification in hydrogeology and hydrogeophysics.
\newblock \emph{Advances in Water Resources}, 110:\penalty0 166--181, 2017.
\newblock \doi{10.1016/j.advwatres.2017.10.014}.

\bibitem[Liu(2026)]{deepgprsoftware}
L.~Liu.
\newblock {DeepGPR} (version 0.1.3).
\newblock Python Package Index, 2026.
\newblock URL \url{https://pypi.org/project/DeepGPR/0.1.3/}.

\bibitem[Liu et~al.(2023)Liu, Cao, Lu, Yang, Wei, Li, Jiang, and Yang]{liu23}
L.~Liu, L.~Cao, C.~Lu, X.~Yang, T.~Wei, X.~Li, H.~Jiang, and L.~Yang.
\newblock A denoising method based on {CycleGAN} with attention mechanisms for
  improving the hidden distress features of pavement.
\newblock \emph{Scientific Reports}, 13:\penalty0 13910, 2023.
\newblock \doi{10.1038/s41598-023-41212-3}.

\bibitem[Liu et~al.(2026a)Liu, Song, He, Wang, Feng, and Liu]{liu26cageo}
L.~Liu, C.~Song, L.~He, S.~Wang, X.~Feng, and C.~Liu.
\newblock Fast ground penetrating radar dual-parameter full waveform inversion
  method accelerated by hybrid compilation of {CUDA} kernel function and
  {PyTorch}.
\newblock \emph{Computers \& Geosciences}, 209:\penalty0 106101, 2026a.
\newblock \doi{10.1016/j.cageo.2025.106101}.

\bibitem[Liu et~al.(2026b)Liu, Song, Richardson, He, Lu, Feng, and
  Liu]{deepgpr}
L.~Liu, C.~Song, A.~Richardson, L.~He, Q.~Lu, X.~Feng, and C.~Liu.
\newblock {DeepGPR}: A high-performance deep learning framework for ground
  penetrating radar full waveform inversion using multi-scale structural
  similarity loss function.
\newblock \emph{Journal of Geophysics and Engineering}, page gxag139, 2026b.
\newblock \doi{10.1093/jge/gxag139}.

\bibitem[Meles et~al.(2010)Meles, van~der Kruk, Greenhalgh, Ernst, Maurer, and
  Green]{meles10}
G.~A. Meles, J.~van~der Kruk, S.~A. Greenhalgh, J.~R. Ernst, H.~Maurer, and
  A.~G. Green.
\newblock A new vector waveform inversion algorithm for simultaneous updating
  of conductivity and permittivity parameters from combination
  crosshole/borehole-to-surface {GPR} data.
\newblock \emph{IEEE Transactions on Geoscience and Remote Sensing},
  48\penalty0 (9):\penalty0 3391--3407, 2010.
\newblock \doi{10.1109/TGRS.2010.2046670}.

\bibitem[Nur et~al.(1998)Nur, Mavko, Dvorkin, and Galmudi]{nur}
A.~Nur, G.~Mavko, J.~Dvorkin, and D.~Galmudi.
\newblock Critical porosity: A key to relating physical properties to porosity
  in rocks.
\newblock \emph{The Leading Edge}, 17\penalty0 (3):\penalty0 357--362, 1998.
\newblock \doi{10.1190/1.1437977}.

\bibitem[Oldenburg and Li(1999)]{oldenburg99}
D.~W. Oldenburg and Y.~Li.
\newblock Estimating depth of investigation in {DC} resistivity and {IP}
  surveys.
\newblock \emph{Geophysics}, 64\penalty0 (2):\penalty0 403--416, 1999.
\newblock \doi{10.1190/1.1444545}.

\bibitem[Pan et~al.(2016)Pan, Xia, Xu, Gao, and Xu]{pan16}
Y.~Pan, J.~Xia, Y.~Xu, L.~Gao, and Z.~Xu.
\newblock Love-wave waveform inversion in time domain for shallow shear-wave
  velocity.
\newblock \emph{Geophysics}, 81\penalty0 (1):\penalty0 R1--R14, 2016.
\newblock \doi{10.1190/geo2014-0225.1}.

\bibitem[Parsekian et~al.(2015)Parsekian, Singha, Minsley, Holbrook, and
  Slater]{parsekian15}
A.~D. Parsekian, K.~Singha, B.~J. Minsley, W.~S. Holbrook, and L.~Slater.
\newblock Multiscale geophysical imaging of the critical zone.
\newblock \emph{Reviews of Geophysics}, 53\penalty0 (1):\penalty0 1--26, 2015.
\newblock \doi{10.1002/2014RG000465}.

\bibitem[Qin(2023)]{qindata}
T.~Qin.
\newblock Shallow-seismic and multi-offset ground-penetrating radar data
  acquired at the {Rheinstetten} test site.
\newblock Karlsruhe Institute of Technology, 2023.
\newblock URL \url{https://doi.org/10.35097/1709}.

\bibitem[Qin et~al.(2022)Qin, Bohlen, and Pan]{qin22}
T.~Qin, T.~Bohlen, and Y.~Pan.
\newblock Indirect joint petrophysical inversion of synthetic shallow-seismic
  and multi-offset ground-penetrating radar data.
\newblock \emph{Geophysical Journal International}, 229\penalty0 (3):\penalty0
  1770--1784, 2022.
\newblock \doi{10.1093/gji/ggac021}.

\bibitem[Qin et~al.(2023)Qin, Bohlen, and Allroggen]{qindisp}
T.~Qin, T.~Bohlen, and N.~Allroggen.
\newblock Full-waveform inversion of ground-penetrating radar data in
  frequency-dependent media involving permittivity attenuation.
\newblock \emph{Geophysical Journal International}, 232\penalty0 (1):\penalty0
  504--522, 2023.
\newblock \doi{10.1093/gji/ggac319}.

\bibitem[Qin et~al.(2024a)Qin, Bohlen, Allroggen, Klotzsche, and
  Pan]{qinsubset24}
T.~Qin, T.~Bohlen, N.~Allroggen, A.~Klotzsche, and Y.~Pan.
\newblock Application of subset full-waveform inversion to multioffset surface
  ground-penetrating radar data.
\newblock \emph{IEEE Transactions on Geoscience and Remote Sensing},
  62:\penalty0 4505113, 2024a.
\newblock \doi{10.1109/TGRS.2024.3388480}.

\bibitem[Qin et~al.(2024b)Qin, Bohlen, and Pan]{qin24}
T.~Qin, T.~Bohlen, and Y.~Pan.
\newblock Indirect joint petrophysical inversion of shallow-seismic and
  multi-offset ground-penetrating radar field data.
\newblock \emph{Geophysical Journal International}, 237\penalty0 (2):\penalty0
  974--988, 2024b.
\newblock \doi{10.1093/gji/ggae086}.

\bibitem[Richardson(2026)]{deepwave}
A.~Richardson.
\newblock {Deepwave} (version 0.1.0).
\newblock Zenodo, 2026.
\newblock URL \url{https://doi.org/10.5281/zenodo.3829886}.
\newblock Versioned release:
  \mbox{\url{https://github.com/ar4/deepwave/releases/tag/v0.1.0}}.

\bibitem[Robinson et~al.(2008)Robinson, Campbell, Hopmans, Hornbuckle, Jones,
  Knight, Ogden, Selker, and Wendroth]{robinson08}
D.~A. Robinson, C.~S. Campbell, J.~W. Hopmans, B.~K. Hornbuckle, S.~B. Jones,
  R.~Knight, F.~Ogden, J.~Selker, and O.~Wendroth.
\newblock Soil moisture measurement for ecological and hydrological
  watershed-scale observatories: A review.
\newblock \emph{Vadose Zone Journal}, 7\penalty0 (1):\penalty0 358--389, 2008.
\newblock \doi{10.2136/vzj2007.0143}.

\bibitem[Shin et~al.(2001)Shin, Jang, and Min]{shin01}
C.~Shin, S.~Jang, and D.-J. Min.
\newblock Improved amplitude preservation for prestack depth migration by
  inverse scattering theory.
\newblock \emph{Geophysical Prospecting}, 49\penalty0 (5):\penalty0 592--606,
  2001.
\newblock \doi{10.1046/j.1365-2478.2001.00279.x}.

\bibitem[Sitzmann et~al.(2020)Sitzmann, Martel, Bergman, Lindell, and
  Wetzstein]{sitzmann}
V.~Sitzmann, J.~N.~P. Martel, A.~W. Bergman, D.~B. Lindell, and G.~Wetzstein.
\newblock Implicit neural representations with periodic activation functions.
\newblock In \emph{Advances in Neural Information Processing Systems},
  volume~33, pages 7462--7473, 2020.

\bibitem[Song and Alkhalifah(2020)]{song20}
C.~Song and T.~Alkhalifah.
\newblock Efficient wavefield inversion with outer iterations and total
  variation constraint.
\newblock \emph{IEEE Transactions on Geoscience and Remote Sensing},
  58\penalty0 (8):\penalty0 5836--5846, 2020.
\newblock \doi{10.1109/TGRS.2020.2971697}.

\bibitem[Song and Alkhalifah(2022)]{song22}
C.~Song and T.~Alkhalifah.
\newblock Wavefield reconstruction inversion via physics-informed neural
  networks.
\newblock \emph{IEEE Transactions on Geoscience and Remote Sensing},
  60:\penalty0 5908012, 2022.
\newblock \doi{10.1109/TGRS.2021.3123122}.

\bibitem[Song et~al.(2023)Song, Wang, Richardson, and Liu]{song23}
C.~Song, Y.~Wang, A.~Richardson, and C.~Liu.
\newblock Weighted envelope correlation-based waveform inversion using
  automatic differentiation.
\newblock \emph{IEEE Transactions on Geoscience and Remote Sensing},
  61:\penalty0 4505011, 2023.
\newblock \doi{10.1109/TGRS.2023.3300127}.

\bibitem[Song et~al.(2026)Song, Alkhalifah, {Bin Waheed}, Wang, and
  Liu]{song26}
C.~Song, T.~Alkhalifah, U.~{Bin Waheed}, S.~Wang, and C.~Liu.
\newblock Physics-constrained deep-learning-based full-waveform inversion: A
  practical source-independent strategy with two real data applications.
\newblock \emph{IEEE Transactions on Geoscience and Remote Sensing},
  64:\penalty0 5903813, 2026.
\newblock \doi{10.1109/TGRS.2026.3658747}.

\bibitem[Sun et~al.(2023)Sun, Innanen, Zhang, and Trad]{sun}
J.~Sun, K.~Innanen, T.~Zhang, and D.~Trad.
\newblock Implicit seismic full waveform inversion with deep neural
  representation.
\newblock \emph{Journal of Geophysical Research: Solid Earth}, 128\penalty0
  (3):\penalty0 e2022JB025964, 2023.
\newblock \doi{10.1029/2022JB025964}.

\bibitem[Topp et~al.(1980)Topp, Davis, and Annan]{topp80}
G.~C. Topp, J.~L. Davis, and A.~P. Annan.
\newblock Electromagnetic determination of soil water content: Measurements in
  coaxial transmission lines.
\newblock \emph{Water Resources Research}, 16\penalty0 (3):\penalty0 574--582,
  1980.
\newblock \doi{10.1029/WR016i003p00574}.

\bibitem[Vereecken et~al.(2014)Vereecken, Huisman, Pachepsky, Montzka, van~der
  Kruk, Bogena, Weiherm{\"u}ller, Herbst, Martinez, and
  Vanderborght]{vereecken14}
H.~Vereecken, J.~A. Huisman, Y.~Pachepsky, C.~Montzka, J.~van~der Kruk,
  H.~Bogena, L.~Weiherm{\"u}ller, M.~Herbst, G.~Martinez, and J.~Vanderborght.
\newblock On the spatio-temporal dynamics of soil moisture at the field scale.
\newblock \emph{Journal of Hydrology}, 516:\penalty0 76--96, 2014.
\newblock \doi{10.1016/j.jhydrol.2013.11.061}.

\bibitem[Virieux(1984)]{virieux84}
J.~Virieux.
\newblock {SH}-wave propagation in heterogeneous media: Velocity-stress
  finite-difference method.
\newblock \emph{Geophysics}, 49\penalty0 (11):\penalty0 1933--1942, 1984.
\newblock \doi{10.1190/1.1441605}.

\bibitem[Wagner et~al.(2019)Wagner, Mollaret, G{\"u}nther, Kemna, and
  Hauck]{wagner19}
F.~M. Wagner, C.~Mollaret, T.~G{\"u}nther, A.~Kemna, and C.~Hauck.
\newblock Quantitative imaging of water, ice and air in permafrost systems
  through petrophysical joint inversion of seismic refraction and electrical
  resistivity data.
\newblock \emph{Geophysical Journal International}, 219\penalty0 (3):\penalty0
  1866--1875, 2019.
\newblock \doi{10.1093/gji/ggz402}.

\bibitem[Wang et~al.(2003)Wang, Simoncelli, and Bovik]{ssim}
Z.~Wang, E.~P. Simoncelli, and A.~C. Bovik.
\newblock Multiscale structural similarity for image quality assessment.
\newblock In \emph{Proceedings of the 37th Asilomar Conference on Signals,
  Systems and Computers}, volume~2, pages 1398--1402, 2003.
\newblock \doi{10.1109/ACSSC.2003.1292216}.

\bibitem[Wu and McMechan(2019)]{wu19}
Y.~Wu and G.~A. McMechan.
\newblock Parametric convolutional neural network-domain full-waveform
  inversion.
\newblock \emph{Geophysics}, 84\penalty0 (6):\penalty0 R881--R896, 2019.
\newblock \doi{10.1190/geo2018-0224.1}.

\bibitem[Xia et~al.(1999)Xia, Miller, and Park]{xia99}
J.~Xia, R.~D. Miller, and C.~B. Park.
\newblock Estimation of near-surface shear-wave velocity by inversion of
  {Rayleigh} waves.
\newblock \emph{Geophysics}, 64\penalty0 (3):\penalty0 691--700, 1999.
\newblock \doi{10.1190/1.1444578}.

\bibitem[Yang and Ma(2025)]{yangma25}
F.~Yang and J.~Ma.
\newblock Gabor wavelet-activation implicit neural learning for full-waveform
  inversion.
\newblock \emph{Geophysics}, 90\penalty0 (3):\penalty0 R71--R87, 2025.
\newblock \doi{10.1190/geo2024-0038.1}.

\bibitem[Yee(1966)]{yee}
K.~S. Yee.
\newblock Numerical solution of initial boundary value problems involving
  {Maxwell}'s equations in isotropic media.
\newblock \emph{IEEE Transactions on Antennas and Propagation}, 14\penalty0
  (3):\penalty0 302--307, 1966.
\newblock \doi{10.1109/TAP.1966.1138693}.

\bibitem[Yu et~al.(2026)Yu, Huisman, Klotzsche, Tao, and Zhang]{yu26}
Y.~Yu, J.~A. Huisman, A.~Klotzsche, X.~Tao, and K.~Zhang.
\newblock Coupled {Bayesian} inversion of time-lapse dispersive ground
  penetrating radar data to estimate soil hydraulic parameters.
\newblock \emph{Journal of Hydrology}, 674:\penalty0 135435, 2026.
\newblock \doi{10.1016/j.jhydrol.2026.135435}.

\bibitem[Zhang et~al.(2025)Zhang, Feng, Bano, Liu, Liu, and Wang]{zhangswc25}
M.~H. Zhang, X.~Feng, M.~Bano, C.~Liu, Q.~Liu, and X.~Wang.
\newblock Soil water content estimation by using ground penetrating radar data
  full waveform inversion with grey wolf optimizer algorithm.
\newblock \emph{Vadose Zone Journal}, 24\penalty0 (1):\penalty0 e20379, 2025.
\newblock \doi{10.1002/vzj2.20379}.

\bibitem[Zhu et~al.(2022)Zhu, Xu, Darve, Biondi, and Beroza]{zhu22}
W.~Zhu, K.~Xu, E.~Darve, B.~Biondi, and G.~C. Beroza.
\newblock Integrating deep neural networks with full-waveform inversion:
  Reparameterization, regularization, and uncertainty quantification.
\newblock \emph{Geophysics}, 87\penalty0 (1):\penalty0 R93--R109, 2022.
\newblock \doi{10.1190/geo2020-0933.1}.

\end{thebibliography}

\end{document}